\documentclass[12pt,onecolumn]{IEEEtran}

\usepackage[utf8]{inputenc}
\usepackage[T1]{fontenc}

\usepackage{amsmath,amssymb,amsthm,mathtools,bm}
\usepackage{bbm,latexsym}
\usepackage{float}
\usepackage{graphicx,epic,eepic,epsfig}
\usepackage{xcolor}

\usepackage{enumerate,enumitem}
\usepackage{cite,booktabs,tabularx}
\usepackage{verbatim,microtype,lipsum}
\usepackage{tcolorbox}
\tcbuselibrary{breakable}
\usepackage{amsmath}
\allowdisplaybreaks[4]
\usepackage[
colorlinks=true,
linkcolor=blue,
anchorcolor=blue,
citecolor=red
]{hyperref}

\allowdisplaybreaks[4]
\theoremstyle{plain}
\newtheorem{theorem}{Theorem}[section]
\renewcommand{\thetheorem}{\arabic{section}.\arabic{theorem}}

\newtheorem{lemma}[theorem]{Lemma}
\newtheorem{proposition}[theorem]{Proposition}
\newtheorem{corollary}[theorem]{Corollary}

\theoremstyle{definition}
\newtheorem{definition}[theorem]{Definition}

\theoremstyle{remark}
\newtheorem{remark}[theorem]{Remark}

\newcommand{\nb}{\nonumber}
\newcommand{\tr}{\operatorname{Tr}}
\newcommand{\supp}{\operatorname{supp}}
\newcommand{\id}{\operatorname{id}}
\newcommand{\Sset}{\mathcal{S}}
\newcommand{\Sp}{\mathcal{S}_{+}}
\newcommand{\F}{F}
\newcommand{\cT}{\mathcal{T}}
\newcommand{\ket}[1]{\lvert#1\rangle}
\newcommand{\bra}[1]{\langle#1\rvert}
\newcommand{\pin}[1]{\mathcal{P}_{#1}}
\newcommand{\Dtilde}{D}
\newcommand{\Itilde}{I^{\uparrow}}

\title{Strong Converse Exponents of Quantum Convex Splitting and Related Tasks}
\author{Shi-Bing Li and Ke Li\\[0.5em]
{\normalsize Institute for Advanced Study in Mathematics,}\\
{\normalsize Harbin Institute of Technology, Harbin, Heilongjiang, 150001, China
}}
\hypersetup{
pdftitle={Strong Converse Exponents of Quantum Convex Splitting and Related Tasks},
pdfauthor={}
}
\begin{document}
\ifdefined\JournalLayout\onecolumn\fi
\maketitle

\begin{abstract}
We determine strong converse exponents for several quantum information tasks using convex splitting as the starting point, with errors measured in purified distance. We first establish the achievability bound for quantum convex splitting. Each convex-split construction induces an entanglement-assisted quantum state-splitting protocol without increasing the error, thereby yielding the achievability bound for state splitting. For the optimality part, we derive a matching converse bound for state splitting and use the same conversion to obtain the converse for convex splitting with optimization over the auxiliary state. These results give exact strong converse exponents characterized by the club-sandwiched mutual information.
The known one-shot equivalence between quantum state splitting and quantum state merging then yields the strong converse exponent of entanglement-assisted quantum state merging under a communication constraint. Combining this result with the one-shot equivalence between quantum state merging and catalytic quantum decoupling further determines the strong converse exponent of catalytic quantum decoupling with the reference state fixed to the source marginal.
In addition, the convex-split construction produces feasible smoothing states that preserve the reference marginal for partially smoothed mutual max-information, yielding the exact strong converse exponent in purified distance.
\end{abstract}

\section{Introduction}\label{sec:introduction}
Quantum convex splitting is a basic primitive for reducing
correlations by randomizing the location of a quantum subsystem.
Given a bipartite source state $\rho_{RB}$ and an auxiliary state
$\sigma_B$, the construction places $\rho_{RB}$ on $R$ and
one of $M$ candidate output registers $B_1,\ldots,B_M$,
fills the remaining registers with copies of $\sigma_B$,
and averages uniformly over the possible positions.
These candidate output registers are referred to as ports.
Under the support condition
$\supp\rho_B\subseteq\supp\sigma_B$, the resulting
convex-split state approaches the product state
$\rho_R\otimes\sigma_B^{\otimes M}$ as the number of ports
increases.
Introduced by Anshu, Devabathini, and Jain as a tool for
entanglement-assisted quantum communication, convex splitting
has found applications in quantum message compression, state
splitting, state redistribution, and channel
simulation~\cite{ADJ17,AJW18Redistribution,AJW18SlepianWolf,
AJW19Networks,AJW19Measurement,Majenz17,AHJ18,BCG25,
ABJT20,RMT23,LYRel24,CG23}.

A central operational application is quantum state splitting.
For a pure state $\psi_{RAB}$, Alice initially holds $A$ and
$B$, while $R$ is an inaccessible reference. The task is to
transfer $B$ to Bob while retaining $A$ at Alice and preserving
the joint state. Alice and Bob may use unrestricted preshared entanglement and limited quantum communication~\cite{ADHW09,BCR11}.
For an independent and identically distributed source
$\psi_{RAB}^{\otimes n}$, the minimum asymptotic quantum
communication rate required for reliable state splitting is
$\tfrac12 I(R:B)_\psi$, where $I(R:B)_\psi$ denotes the
quantum mutual information of the marginal
$\psi_{RB}$~\cite{Devetak06,ADHW09,BCR11}.
State splitting is also a fundamental building block for
quantum channel simulation and the quantum reverse Shannon
theorem~\cite{BCR11,LYRel24}. Convex splitting provides a
direct construction of state-splitting protocols, since each
convex-split construction can be converted into a protocol
without increasing the purified-distance
error~\cite{ADJ17}.

Beyond identifying the resources required for reliable convex splitting and state splitting, it is important to characterize the performance
when the available resources are insufficient. In this strong
converse regime, the optimal error approaches one, and the
strong converse exponent quantifies the exponential rate of
this convergence. For state splitting, R\'enyi-entropy
methods give exponential converse bounds below the
communication threshold~\cite{LWD16}. Refined characterizations of state splitting have also been
developed through partially smoothed information measures and
moderate-deviation analysis~\cite{ABJT20,RMT23}.
For convex splitting, Li and Yao derived relative entropy bounds
in their analysis of catalytic decoupling~\cite{LYRel24}, and Cheng
and Gao established the achievability bounds for error exponents
in trace distance~\cite{CG23}. More recently, Cheng, Gao, Li, and Qiu
obtained matching optimal bounds, determining the exact
reliability function and strong converse exponent for uniform convex
splitting in trace distance~\cite{cheng2026exponential}.

In this work, we determine the exact strong converse exponents
of quantum convex splitting and entanglement-assisted quantum
state splitting in purified distance. Our results apply to
arbitrary finite-dimensional sources and establish that
protocols constructed from convex splitting attain the optimal
state-splitting performance at the exponential scale.

We express the strong converse exponents in terms of squared fidelity
$F$. Since the purified distance is $P=\sqrt{1-F}$, we have
\[
  1-P\le F=1-P^2\le 2(1-P).
\]
Hence $F$ and $1-P$ have the same asymptotic exponential decay rate.
The fidelity exponents below therefore characterize the rate at which
the purified-distance error approaches one.

For convex splitting, we consider both a fixed auxiliary state
$\sigma_B^{\otimes n}$ and an auxiliary state $\omega_{B^n}$
optimized over all states on $B^n$ at each blocklength.
Let $F_{\mathrm{cs}}(\rho,\sigma,M)$ denote the squared
fidelity between the convex-split state and its product
comparison state $\rho_R\otimes\sigma_B^{\otimes M}$.
For every sequence of positive integers $M_n$ satisfying
$n^{-1}\log M_n\to r\ge0$ as $n\to\infty$, we prove
\begin{equation}\label{eq:intro-cs-opt}
\begin{aligned}
&\lim_{n\to\infty}-\frac1n\log
\sup_{\omega_{B^n}\in\Sset(B^n)}
F_{\mathrm{cs}}(\rho^{\otimes n},\omega_{B^n},M_n)
=
\max_{\alpha\in[\frac12,1]}
\frac{1-\alpha}{\alpha}
\left\{I_\alpha^{\frac{1-2\alpha}{1-\alpha},\uparrow}(B:R)_\rho-r\right\},
\end{aligned}
\end{equation}
and
\begin{equation}\label{eq:intro-cs-fixed}
\begin{aligned}
&\lim_{n\to\infty}-\frac1n\log
F_{\mathrm{cs}}(\rho^{\otimes n},\sigma_B^{\otimes n},M_n)
=
\max_{\alpha\in[\frac12,1]}
\frac{1-\alpha}{\alpha}
\left\{I_\alpha^{\frac{1-2\alpha}{1-\alpha}}(B:R)_{\rho;\sigma}-r\right\},
\end{aligned}
\end{equation}
where the second identity assumes
$\supp\rho_B\subseteq\supp\sigma_B$.
Here $I_\alpha^{\frac{1-2\alpha}{1-\alpha}}(B:R)_{\rho;\sigma}$ and
$I_\alpha^{\frac{1-2\alpha}{1-\alpha},\uparrow}(B:R)_\rho$ are the
club-sandwiched mutual information for fixed $\sigma_B$
and its infimum over $\sigma_B$, respectively, as defined in
\eqref{eq:club-information-fixed} and
\eqref{eq:club-information-opt}. The right-hand sides of \eqref{eq:intro-cs-opt} and \eqref{eq:intro-cs-fixed}
are positive for $r<I(R:B)_\rho$ and
$r<D(\rho\|\rho_R\otimes\sigma)$, respectively.

For quantum state splitting, let $F_{\mathrm{sp}}(\psi,d)$
denote the optimal squared fidelity achievable with a quantum
message of dimension at most $d$ and unrestricted preshared
entanglement. For every $q\ge0$, we establish
\begin{equation}\label{eq:intro}
\begin{aligned}
&\lim_{n\to\infty}-\frac1n\log
F_{\mathrm{sp}}(\psi^{\otimes n},\lfloor2^{nq}\rfloor)
=
\max_{\alpha\in[\frac12,1]}
\frac{1-\alpha}{\alpha}
\left\{I_\alpha^{\frac{1-2\alpha}{1-\alpha},\uparrow}(B:R)_{\psi_{RB}}-2q\right\}.
\end{aligned}
\end{equation}
The right-hand side of \eqref{eq:intro} is positive when $2q<I(R:B)_\psi$.

Our analysis begins with the achievability bound for convex splitting and then uses the associated state-splitting protocol to obtain the achievability bound for state splitting. For optimality, we first establish a converse for state splitting. Because every convex-split construction induces an admissible state-splitting protocol with no larger error, this converse also bounds convex splitting with optimization over the auxiliary state. The fidelity inequality underlying the converse gives the corresponding bound for fixed auxiliary states that are tensor powers. This establishes matching bounds for both tasks while preserving the reference marginal throughout.

Building on these two results, we also determine the strong converse exponents of several related information-processing tasks. First, known one-shot equivalences give the strong converse exponents of entanglement-assisted quantum state merging under a communication constraint and catalytic quantum decoupling. The one-shot equivalence between state merging and catalytic decoupling was established explicitly by Li and Yao~\cite[Proposition~11]{LYRel24}, and its connection with state splitting follows from protocol reversal~\cite{BCR11}. In the entanglement-assisted information decoupling, the reference state is fixed to the source marginal. This specifies a different optimization from the setting in which both product-states are optimized, whose strong converse exponent was studied by Li and Yao~\cite{LY24}.

Second, we determine the strong converse exponent of partially smoothed mutual max-information in purified distance for arbitrary finite-dimensional states. Partial smoothing incorporates a constraint on the reference marginal and therefore reflects the restrictions of the operational tasks considered here~\cite{ABJT20}. Our result extends the pure-state purified-distance characterization of Berta and Yao to general mixed states~\cite[Theorem~5]{BY25}. Taking the auxiliary state to be maximally mixed also recovers the strong converse exponent of partially smoothed conditional min-entropy established by Berta, Cheng, Rubboli, and Tomamichel~\cite[Theorem~A.1]{BCRT26}.

Table~\ref{tab:results} summarizes these strong converse exponents in
purified distance.

\textit{Note added:} Two recent independent works, Singh and Wilde~\cite{SinghWilde2026}, and George, Berta, and Tomamichel~\cite{GeorgeBertaTomamichel2026}, have established the exact strong converse exponent for quantum state redistribution. By specializing their quantum state redistribution results, they obtained the strong converse exponents for quantum state splitting and state merging. Furthermore, Singh and Wilde~\cite{SinghWilde2026} derived the strong converse exponent for decoupling with a fixed reference marginal, using the equivalence between state merging and decoupling. These results, although different in formula from ours, are consistent with the corresponding strong converse exponents of the present work.

The paper is organized as follows. Section~\ref{sec:preliminaries}
introduces the notation and information quantities, and
Section~\ref{sec:model} gives the problem statements and main
results. Section~\ref{sec:achievability} proves the achievability
bounds for convex splitting and state splitting, followed by their
matching optimality bounds in Section~\ref{sec:converse}.
Sections~\ref{sec:applications} and~\ref{sec:smoothing} present the
applications to catalytic decoupling and state merging, and to
partially smoothed information measures, respectively.
Section~\ref{sec:discussion} concludes with a discussion of further
questions. Appendix~\ref{app:information} contains the additivity,
continuity, and endpoint properties required for the strong converse exponent formulas.
\begin{table}[H]
\centering
\caption{Strong converse exponents in purified distance.}
\label{tab:results}
\begingroup
\renewcommand{\baselinestretch}{1}
\ifdefined\JournalLayout\small\else\footnotesize\fi
\setlength{\tabcolsep}{5pt}
\renewcommand{\arraystretch}{1.1}
\newcommand{\tableformula}[2]{\(\displaystyle #1\)\par\nobreak
  \vspace{3pt}{\scriptsize #2}}
\begin{tabularx}{0.6\textwidth}{@{}
 >{\raggedright\arraybackslash}p{0.3\textwidth}
 >{\centering\arraybackslash}X@{}}
\toprule
\textbf{Task} & \textbf{Strong converse exponent} \\
\midrule
Quantum state splitting &
\tableformula{
 \max_{\alpha\in[\frac{1}{2},1]}
 \frac{1-\alpha}{\alpha}
 \bigl[ I_\alpha^{\lambda,\uparrow}(B:R)_{\psi_{RB}}-2q\bigr]}
 {Theorem~\ref{thm:main}} \\
\addlinespace[6pt]
State merging\par (quantum communication cost) &
\tableformula{
 \max_{\alpha\in[\frac{1}{2},1]}
 \frac{1-\alpha}{\alpha}
 \bigl[ I_\alpha^{\lambda,\uparrow}(B:R)_{\psi_{RB}}-2q\bigr]}
 {Corollary~\ref{cor:merging-exponent}} \\
\addlinespace[6pt]
Catalytic decoupling\par (reference state $\rho_R$) &
\tableformula{
 \max_{\alpha\in[\frac{1}{2},1]}
 \frac{1-\alpha}{\alpha}
 \bigl[ I_\alpha^{\lambda,\uparrow}(B:R)_{\rho_{RB}}-2q\bigr]}
 {Corollary~\ref{cor:dec-exponent}} \\
\addlinespace[6pt]
Convex splitting\par (optimized $\omega_{B^n}$) &
\tableformula{
 \max_{\alpha\in[\frac{1}{2},1]}
 \frac{1-\alpha}{\alpha}
 \bigl[ I_\alpha^{\lambda,\uparrow}(B:R)_{\rho_{RB}}-r\bigr]}
 {Theorem~\ref{thm:cs}} \\
\addlinespace[6pt]
Convex splitting\par (fixed $\sigma_B^{\otimes n}$) &
\tableformula{
 \max_{\alpha\in[\frac{1}{2},1]}
 \frac{1-\alpha}{\alpha}
 \bigl[ I_\alpha^\lambda(B:R)_{\rho_{RB};\sigma_B}-r\bigr]}
 {Theorem~\ref{thm:cs}} \\
\addlinespace[6pt]
Partially smoothed mutual max-information &
\tableformula{
 \max_{\alpha\in[\frac{1}{2},1]}
 \frac{1-\alpha}{\alpha}
 \bigl[ I_\alpha^{\lambda,\uparrow}(B:R)_{\rho_{RB}}-r\bigr]}
 {Theorem~\ref{thm:smoothing};
  pure states:~\cite[Theorem~5]{BY25}} \\
\bottomrule
\end{tabularx}
\par\smallskip
\begin{minipage}{0.6\textwidth}
\raggedright
Here $q$ denotes the quantum communication rate for state splitting
and state merging, and the logarithm of the discarded dimension per
copy for catalytic decoupling. For convex splitting,
$r=\lim_{n\to\infty}n^{-1}\log M_n$; for partial smoothing, $nr$ is
the threshold imposed on the mutual max-information of $n$ copies.
State splitting and merging allow arbitrary preshared entanglement.
The splitting and merging rows use the pure source $\psi_{RAB}$;
in the merging task, $B$ is transferred to the party holding $A$.
For decoupling, convex splitting, and partial smoothing, $\rho_{RB}$
denotes the independently specified bipartite source.
Throughout the table, $\lambda=\frac{1-2\alpha}{1-\alpha}$ for
$\frac12\le\alpha<1$, and the contribution at $\alpha=1$ is
defined by continuity to be zero. The club-sandwiched quantities
are defined in~\eqref{eq:club-information-fixed}--\eqref{eq:club-information-opt}.
\end{minipage}
\endgroup
\end{table}

\section{Preliminaries}\label{sec:preliminaries}
\subsection{Basic Notation}\label{sec:exponent-conventions}
Let $\mathcal{H}$ be a finite-dimensional Hilbert space.
$\mathcal{P}(\mathcal{H})$ denotes the set of positive semidefinite
operators on $\mathcal{H}$. The sets of quantum states,
subnormalized quantum states and full-rank states are defined, respectively, as
\begin{align}
\mathcal{S}(\mathcal{H})
:=& \left\{
\rho \in \mathcal{P}(\mathcal{H})
\,\middle|\,
\operatorname{Tr}\rho = 1
\right\}, \notag\\
\mathcal{S}_{\leq}(\mathcal{H})
:=& \left\{
\rho \in \mathcal{P}(\mathcal{H})
\,\middle|\,
\operatorname{Tr}\rho \leq 1
\right\}\notag
\end{align}
and 
\[
\mathcal{S}_{+}(\mathcal{H})
:= \left\{
\rho \in \mathcal{S}(\mathcal{H})
\,\middle|\,
\text{$\rho$ is full rank}
\right\}.
\]
For $\rho\in\mathcal{S}(\mathcal{H})$, let
$\mathcal{S}_{\rho}(\mathcal{H})$ denote the set of quantum states
whose supports are contained in that of $\rho$, i.e.,
\[
\mathcal{S}_{\rho}(\mathcal{H})
:=\left\{\tau\in\mathcal{S}(\mathcal{H})
\,\middle|\,\supp\tau\subseteq\supp\rho\right\}.
\]
The Hilbert space associated with a quantum system $A$ is denoted
by $\mathcal{H}_A$. $|A|$ stands for the dimension of
$\mathcal{H}_A$. For any system $A$, we write $I_A$ for the identity operator on $\mathcal{H}_A$ and
$\pi_A=\frac{I_A}{|A|}$ for the maximally mixed state. For two operators $X,Y$ on
$\mathcal{H}$, we say that $X \geq Y$ if
$X-Y \in \mathcal{P}(\mathcal{H})$.
The notations $\mathcal{P}(\mathcal{H}_A)$,
$\mathcal{S}(\mathcal{H}_A)$,
$\mathcal{S}_{\leq}(\mathcal{H}_A)$, $\mathcal{S}_+(\mathcal{H}_A)$ and $\mathcal{S}_{\rho}(\mathcal{H}_A)$ are abbreviated as
$\mathcal{P}(A)$, $\mathcal{S}(A)$,
$\mathcal{S}_{\leq}(A)$, $\mathcal{S}_+(A)$, and $\mathcal{S}_\rho(A)$ respectively.
The pure state $|\varphi\rangle\langle\varphi|
\in \mathcal{S}(\mathcal{H})$, usually abbreviated as $\varphi$,
is also represented by the unit vector
$|\varphi\rangle \in \mathcal{H}$.

A quantum channel is a completely positive and trace-preserving
(CPTP) linear map. The identity channel on system $R$ is denoted
by $\mathrm{id}_R$.

For $p>0$, write
$\|M\|_p:=(\tr|M|^p)^{1/p}$; for $p<1$ this is a Schatten
quasi-norm. We use $|x|_+=\max\{x,0\}$ for real $x$.
Let $A$ be a Hermitian operator and $A=\sum_\lambda \lambda P_\lambda$ be the spectral
decomposition, where $\lambda$ ranges
over the distinct eigenvalues of $A$ and $P_\lambda$ denotes
the corresponding orthogonal projection. The pinching map
associated with $A$ is defined by
\[
\pin{A}(X)=\sum_\lambda P_\lambda X P_\lambda.
\]
Let $\nu(A)$ denote the number of distinct eigenvalues of $A$.
Then the pinching inequality gives
\[
X\le \nu(A)\,\pin{A}(X)
\]
for every positive semidefinite operator $X$.

For any $\rho, \sigma \in \mathcal{S}_{\leq}(\mathcal{H})$, the squared generalized fidelity
and purified distance are defined, respectively, as
\begin{align}
 F(\rho,\sigma)
 :=&\left(
 \|\sqrt\rho\sqrt\sigma\|_1
 +\sqrt{(1-\operatorname{Tr}\rho)(1-\operatorname{Tr}\sigma)}
 \right)^2,\label{eq:fidelity}\\
 P(\rho,\sigma):= &\sqrt{1-F(\rho,\sigma)}.\label{eq:purified}
\end{align}
Whenever at least one argument is normalized, the second term vanishes,
so $F(\rho,\sigma)=\|\sqrt\rho\sqrt\sigma\|_1^2$. Throughout this paper, $\exp$ and $\log$ are both with base~$2$.

\subsection{Quantum entropies}
Let $\rho$ and $\sigma$ be two positive semi-definite operators. The relative entropy between $\rho$ and $\sigma$ is defined as 
$$D(\rho\|\sigma):=\tr\rho(\log\rho-\log\sigma)$$ 
when $\supp\rho\subseteq\supp\sigma$, and is $+\infty$ otherwise. The max-relative entropy is
$D_{\max}(\rho\|\sigma)=\inf\{\lambda:\rho\le2^\lambda\sigma\}$.
Let $\rho_A\in\mathcal{S}(A)$ and $\rho_{RB}\in\mathcal{S}(RB)$. The von Neumann entropy and conditional von Neumann entropy are defined, respectively, as
\begin{align*}
 H(A)_{\rho_A}:= &-\tr\rho_A\log\rho_A,\\
 H(B|R)_{\rho_{RB}}:= &H(RB)_{\rho_{RB}}-H(R)_{\rho_{R}}.
\end{align*}
The mutual information is $I(R:B)_{\rho_{RB}}:=D(\rho_{RB}\|\rho_R\otimes\rho_B)$.

For any $\alpha\in[\frac{1}{2},1)\cup(1,\infty)$, the sandwiched
R\'enyi divergence~\cite{MLDSFT13,WWY14} between $\rho$ and $\sigma$ is
\begin{equation}\label{eq:sandwiched}
 \Dtilde_\alpha(\rho\|\sigma)
 :=\frac1{\alpha-1}\log\tr
 \left(\sigma^{\frac{1-\alpha}{2\alpha}}\rho
\sigma^{\frac{1-\alpha}{2\alpha}}\right)^\alpha.
\end{equation}
For $\alpha>1$, the expression in~\eqref{eq:sandwiched} applies when
$\supp\rho\subseteq\supp\sigma$; otherwise, the divergence is $+\infty$.
For $\alpha<1$, it is $+\infty$ when $\rho$ and $\sigma$ have orthogonal
supports. Negative powers are evaluated on the support of the operator.
The sandwiched mutual information of the state $\rho_{RB}\in\mathcal{S}(RB)$ is defined as
\begin{align*}
 \Itilde_\alpha(R:B)_\rho
:= &\inf_{\sigma_B\in\Sset(B)}
 \Dtilde_\alpha(\rho_{RB}\|\rho_R\otimes\sigma_B).
\end{align*}
\subsection{Club-sandwiched mutual information}
\label{sec:club-information}
Let $\rho_{RB}\in\mathcal{S}(RB)$ be a state and restrict $R$ to $\supp\rho_R$.
For $\frac{1}{2}<\alpha<1$,
$\frac{1-2\alpha}{1-\alpha}\le\lambda\le0$ and $\eta_R\in\Sp(R)$, $\sigma_B\in\mathcal{S}(B)$, define
\begin{equation}\label{eq:auxiliary-norm}
 h_\alpha^\lambda(\rho_{RB};\eta_R,\sigma_B)
 :=\left\|\sqrt{\rho_{RB}}\left(
 \rho_R^{\frac{(1-\lambda)(1-\alpha)}{2\alpha}}
 \eta_R^{\frac{\lambda(1-\alpha)}{2\alpha}}
 \otimes\sigma_B^{\frac{1-\alpha}{2\alpha}}
 \right)\right\|_{2\alpha}^{2}.
\end{equation}
Every auxiliary state $\eta_R\in\Sp(R)$ has full rank on
$\supp\rho_R$. 
For a fixed auxiliary state $\sigma_B$, define the club-sandwiched
mutual information by
\begin{equation}\label{eq:club-information-fixed}
  I_\alpha^\lambda(B:R)_{\rho_{RB};\sigma_B}
 :=\sup_{\eta_R\in\Sp(R)}\frac{\alpha}{\alpha-1}
  \log h_\alpha^\lambda(\rho_{RB};\eta_R,\sigma_B).
\end{equation}
Optimizing over $\sigma_B$, define
\begin{equation}\label{eq:club-information-opt}
  I_\alpha^{\lambda,\uparrow}(B:R)_{\rho_{RB}}
 :=\inf_{\sigma_B\in\Sset(B)}
I_\alpha^\lambda(B:R)_{\rho_{RB};\sigma_B}.
\end{equation}
Here $\uparrow$ denotes optimization over the auxiliary state $\sigma_B$.

For classical $B$ and $\sigma_B=\rho_B$,
\eqref{eq:club-information-fixed} is the club-sandwiched mutual
information of~\cite[Eq.~(11)]{LQZ}, with $X=B$ and $E=R$.
At $\lambda=0$, these quantities reduce to the sandwiched R\'enyi
divergence and sandwiched mutual information, respectively:
\begin{align}
  I_\alpha^0(B:R)_{\rho_{RB};\sigma_B}
= &\Dtilde_\alpha(\rho_{RB}\|\rho_R\otimes\sigma_B),\notag\\
  I_\alpha^{0,\uparrow}(B:R)_{\rho_{RB}}
= &\Itilde_\alpha(R:B)_{\rho_{RB}}.
 \label{eq:club-zero}
\end{align}
For any allowed $\lambda$, choosing $\eta_R=\rho_R$ gives
$ I_\alpha^{\lambda,\uparrow}(B:R)_\rho
\ge\Itilde_\alpha(R:B)_\rho$.

Throughout this paper, we consider the parameter curve
\[
 \lambda=\frac{1-2\alpha}{1-\alpha},
 \qquad \frac12\le\alpha<1.
\]
Along this curve, we have
\begin{equation}\label{eq:boundary-norm}
 h_\alpha^\lambda(\rho;\eta_R,\sigma_B)
 =\left\|\sqrt\rho\left(
 \sqrt{\rho_R}\eta_R^{\frac{1-2\alpha}{2\alpha}}\otimes\sigma_B^{\frac{1-\alpha}{2\alpha}}
 \right)\right\|_{2\alpha}^{2},
\end{equation}
and both mutual informations are finite and continuous
in $\alpha$ on $[\frac12,1)$, with the fixed auxiliary state $\sigma_B$
satisfying $\supp\rho_B\subseteq\supp\sigma_B$. The endpoint formulas are
\begin{align}
 \lim_{\alpha\uparrow1} I_\alpha^\lambda(B:R)_{\rho;\sigma_B}
= &D(\rho\|\rho_R\otimes\sigma_B),\notag\\
 \lim_{\alpha\uparrow1} I_\alpha^{\lambda,\uparrow}(B:R)_\rho
= &I(R:B)_\rho\label{eq:endpoints}
\end{align}
and
\begin{align}
  I_{\frac{1}{2}}^{0}(B:R)_{\rho;\sigma_B}
= &-\log F(\rho,\rho_R\otimes\sigma_B),\notag\\
  I_{\frac{1}{2}}^{0,\uparrow}(B:R)_\rho
= &-\log\max_{\sigma_B} F(\rho,\rho_R\otimes\sigma_B).\notag
\end{align}
The limits at $\alpha=1$ are proved in Proposition~\ref{prop:threshold};
the limit for fixed $\sigma_B$ uses the support assumption above.
The $\alpha=\frac{1}{2}$ formula is meaningful for every normalized $\sigma_B$,
with $-\log0=+\infty$, even without that support assumption.
Under the stated support convention, the weighted mutual informations
$\frac{1-\alpha}{\alpha} I_\alpha^\lambda(B:R)_{\rho;\sigma_B}$
and $\frac{1-\alpha}{\alpha} I_\alpha^{\lambda,\uparrow}(B:R)_\rho$
have continuous value zero at $\alpha=1$.

In Appendix~\ref{app:information}, Proposition~\ref{prop:tensor} proves
continuity of the weighted information quantities and their expressions
at $\alpha=\frac12$ in terms of fidelity. It also establishes the
following additivity identities:
\begin{align*}
  I_\alpha^{\lambda,\uparrow}(BB':RR')_{\rho\otimes\rho'}
 = & I_\alpha^{\lambda,\uparrow}(B:R)_\rho
+ I_\alpha^{\lambda,\uparrow}(B':R')_{\rho'},\\
  I_\alpha^\lambda(BB':RR')_{\rho\otimes\rho';\sigma\otimes\sigma'}
 = & I_\alpha^\lambda(B:R)_{\rho;\sigma}
+ I_\alpha^\lambda(B':R')_{\rho';\sigma'}.
\end{align*}
Proposition~\ref{prop:threshold} gives the limits in~\eqref{eq:endpoints}
and bounds the mutual informations by their respective
relative-entropy limits for every $\alpha\in[\frac{1}{2},1)$.
These properties hold along the parameter curve specified above.

\section{Problem Statements and Main Results}\label{sec:model}
\subsection{Quantum Convex splitting}\label{sec:csmodel}
\begin{definition}[Quantum Convex splitting]
\label{def:convex-splitting}
Let $\rho=\rho_{RB}$ and $\sigma_B\in\Sset(B)$ be quantum states,
and let $[M]=\{1,\ldots,M\}$ for an integer $M\ge1$.
The procedure consists of the following steps.
\begin{enumerate}
\item Alice holds the register $B$ of the source state $\rho_{RB}$;
the reference register $R$ is left untouched. She appends registers
$B_1,\ldots,B_M$, each isomorphic to $B$, initialized independently
in the state $\sigma$. We refer to the registers $B_1,\ldots,B_M$ as ports.
The initial joint state is therefore
$\rho_{RB}\otimes\bigotimes_{i=1}^M\sigma_{B_i}$.
\item Alice samples $J$ uniformly from $[M]$, independently of the
initial state, and embeds the source register into port $B_J$ by
swapping $B$ with $B_J$. She then discards $B$ and the classical
register containing $J$.
\end{enumerate}
The resulting mixture on $RB_1\cdots B_M$ is
\begin{equation}
\cT_M^\sigma(\rho)
=\frac1M\sum_{j=1}^M\rho_{RB_j}
\otimes\bigotimes_{i\in[M]\setminus\{j\}}\sigma_{B_i}.
\label{eq:convexsplit}
\end{equation}
The aim is to make this mixture close to the product state
$\rho_R\otimes\sigma^{\otimes M}$ using as few ports $M$ as
possible. We quantify the performance by the squared fidelity
\begin{equation}
F_{\mathrm{cs}}(\rho,\sigma,M)
=F\bigl(\cT_M^\sigma(\rho),
\rho_R\otimes\sigma^{\otimes M}\bigr).
\label{eq:Fcs}
\end{equation}
\end{definition}

For fixed $M$ and $\sigma$, this procedure defines the quantum
channel $\cT_M^\sigma$ from $RB$ to $RB_1\cdots B_M$.
For the source $\rho^{\otimes n}$, each port is isomorphic to
$B^n$. The auxiliary state $\omega_{B^n}$ may contain correlations
among the $n$ systems within a port; copies of $\omega_{B^n}$ are
prepared independently in the different ports. This differs from
fixing the auxiliary state to $\sigma_B^{\otimes n}$.

\begin{theorem}\label{thm:cs}
Let $r\ge0$ and $(M_n)_{n\ge1}$ be a sequence of positive integers such that
$n^{-1}\log M_n\to r$ as $n\to\infty$. Then
\begin{align}
\lim_{n\to\infty}-\frac1n\log
\sup_{\sigma_{B^n}\in\Sset(B^n)}
F_{\mathrm{cs}}(\rho^{\otimes n},\sigma_{B^n},M_n)
& = \max_{\alpha\in[\frac{1}{2},1]}\frac{1-\alpha}{\alpha}
\bigl[ I_\alpha^{\lambda,\uparrow}(B:R)_\rho-r\bigr],\label{eq:cs-opt}\\
\lim_{n\to\infty}-\frac1n\log
F_{\mathrm{cs}}(\rho^{\otimes n},\sigma^{\otimes n},M_n)
& = \max_{\alpha\in[\frac{1}{2},1]}\frac{1-\alpha}{\alpha}
\bigl[ I_\alpha^\lambda(B:R)_{\rho;\sigma}-r\bigr],\label{eq:cs-fixed}
\end{align}
where the second identity assumes
$\supp\rho_B\subseteq\supp\sigma$. The right-hand sides of \eqref{eq:cs-opt} and \eqref{eq:cs-fixed}
are positive for $r<I(R:B)_\rho$ and
$r<D(\rho\|\rho_R\otimes\sigma)$, respectively.
\end{theorem}

\subsection{Entanglement-assisted quantum state splitting}
\begin{definition}[Entanglement-assisted quantum state splitting]
\label{def:state-splitting}
Let $\psi_{RAB}$ be a pure quantum state and let $d\ge1$ be an
integer. A protocol consists of the following steps.
\begin{enumerate}
\item Alice initially holds $AB$, and the reference register $R$
is left untouched. Alice and Bob share a finite-dimensional pure
resource state $\Phi_{E_AE_B}$, independent of the source, with
$E_A$ held by Alice and $E_B$ held by Bob. The initial joint state
is $\psi_{RAB}\otimes\Phi_{E_AE_B}$.
\item Alice applies an encoding channel
$\mathcal E:ABE_A\to A'Q$, where $A'\cong A$.
She retains $A'$ and sends the quantum register $Q$, with
$|Q|\le d$, to Bob.
\item Bob applies a decoding channel
$\mathcal D:QE_B\to B'$, where $B'\cong B$.
\end{enumerate}
Both channels may use and discard local ancillary systems.
The only communication is $Q$; there is no additional free
forward classical channel. Allowing pure shared resources is
without loss of generality, since a mixed resource can be
purified by enlarging Alice's share.

The resulting state on $RA'B'$ is
\begin{equation}\label{eq:state-splitting-output}
 \omega_{RA'B'}
 = (\id_{RA'}\otimes\mathcal D)
\bigl[(\id_R\otimes\mathcal E\otimes\id_{E_B})
(\psi_{RAB}\otimes\Phi_{E_AE_B})\bigr].
\end{equation}
The aim is to make this output close to $\psi_{RA'B'}$, the
source state with $A$ and $B$ identified with $A'$ and $B'$, using
as small a message dimension $d$ as possible. Thus Alice retains
the $A$ part and Bob receives the $B$ part, while their correlations
with $R$ are preserved up to the allowed error.
We quantify the optimal performance by the squared fidelity
\begin{equation}\label{eq:state-splitting-fidelity}
 F_{\mathrm{sp}}(\psi,d)
 :=\sup_{\substack{\Phi,\mathcal E,\mathcal D\\|Q|\le d}}
 F(\psi_{RA'B'},\omega_{RA'B'}).
\end{equation}
The supremum ranges over all such protocols, including all
finite dimensions and states of the shared resource; no
entanglement-rate constraint is imposed.
\end{definition}

\begin{theorem}\label{thm:main}
For every finite-dimensional pure source $\psi_{RAB}$ and every
$q\ge0$, we have
\begin{equation}\label{eq:main}
 \lim_{n\to\infty}-\frac1n\log
 F_{\mathrm{sp}}(\psi^{\otimes n},\lfloor2^{nq}\rfloor)=\max_{\alpha\in[\frac{1}{2},1]}\frac{1-\alpha}{\alpha}
\bigl\{ I_\alpha^{\lambda,\uparrow}(B:R)_{\psi_{RB}}-2q\bigr\}.
\end{equation}
The right-hand side of \eqref{eq:main} is positive if and only if $2q<I(R:B)_\psi$.
\end{theorem}

Theorem~\ref{thm:main} is proved in two steps.
Section~\ref{sec:achievability} establishes the convex-split
achievability bound and constructs state-splitting protocols from it.
Section~\ref{sec:converse} proves the matching optimality bounds.

\section{Proof of the Achievability Part}\label{sec:achievability}
The achievability proof combines a log-Euclidean variational argument with a double-blocking procedure, following the approach developed by Mosonyi and Ogawa~\cite{MO17}. Related variational and asymptotic techniques have subsequently been applied to determine strong converse exponents for a variety of information-processing tasks~\cite{LYEA24,LY24,BY25,BYD26,LLY26,RT26}. We first derive an achievability bound for convex splitting using a log-Euclidean expression and then relate it to the club-sandwiched mutual information.

\subsection{The log-Euclidean variational expression}
We define the log-Euclidean counterpart of the club-sandwiched mutual information and derive its variational representation in terms of Umegaki relative entropies.
This representation connects the information quantity to the bound obtained using the auxiliary state $\xi_{RB}$ in the achievability proof.

Let $\rho_{RB}$ and $\sigma_B$ be states satisfying
$\supp\rho_B\subseteq\supp\sigma_B$. For
$\frac12\le\alpha<1$, define the log-Euclidean counterpart of the
club-sandwiched mutual information along the curve
$\lambda=\frac{1-2\alpha}{1-\alpha}$ by
\begin{equation}\label{eq:log-euclidean-information}
I_\alpha^{\mathrm b,\lambda}(B:R)_{\rho;\sigma_B}
:=
\sup_{\eta_R\in\Sp(R)}
\frac{1}{\alpha-1}\log\tr
2^{\alpha[\log\rho_{RB}+\log\rho_R]
+(1-2\alpha)\log\eta_R
+(1-\alpha)\log\sigma_B}.
\end{equation}
If $\rho_{RB}$ or $\sigma_B$ is not of full rank, the trace
expression in~\eqref{eq:log-euclidean-information} is understood as
\[
\lim_{\varepsilon\downarrow0}
\tr 2^{
\begin{aligned}
\alpha\bigl[
\log(\rho_{RB}+\varepsilon I_{RB})
+\log(\rho_R+\varepsilon I_R)\bigr]
+(1-2\alpha)\log\eta_R
+(1-\alpha)\log(\sigma_B+\varepsilon I_B)
\end{aligned}
},
\]
where the limit is taken for each fixed $\eta_R$ before
the supremum.

Under the stated support assumption, the variational formulas
below have effective minimizing domain $\Sset_\rho(RB)$,
on which all relative entropies are finite. Equivalently,
the minimization may be taken over $\Sset(RB)$ by assigning
the objective the value $+\infty$ outside $\Sset_\rho(RB)$.
At $\alpha=1$, the weighted expression
$\frac{1-\alpha}{\alpha}
I_\alpha^{\mathrm b,\lambda}(B:R)_{\rho;\sigma_B}$
is defined by continuous extension and equals zero.

\begin{lemma}\label{lem:LE}
Let $\rho_{RB}\in\mathcal{S}(RB)$ and $\sigma_B\in\mathcal{S}(B)$ be states satisfying
$\supp\rho_B\subseteq\supp\sigma_B$. For any $\alpha\in[\frac12,1]$, we have
\begin{equation}\label{eq:LE}
\begin{split}
\frac{1-\alpha}{\alpha}
I_\alpha^{\mathrm b,\lambda}(B:R)_{\rho;\sigma_B}
=&\min_{\xi_{RB}\in\Sset(RB)}
\biggl\{D(\xi_{RB}\|\rho)+D(\xi_R\|\rho_R)
+\frac{1-\alpha}{\alpha}D(\xi_{RB}\|\xi_R\otimes\sigma_B)\biggr\}.
\end{split}
\end{equation}
Moreover, for every $r\ge0$,
\begin{equation}\label{eq:V}
\begin{split}
&\max_{\alpha\in[\frac12,1]}\frac{1-\alpha}{\alpha}
\left\{I_\alpha^{\mathrm b,\lambda}(B:R)_{\rho;\sigma_B}-r\right\}
=\min_{\xi_{RB}\in\Sset(RB)}
\bigl\{D(\xi_{RB}\|\rho)+D(\xi_R\|\rho_R)
+|D(\xi_{RB}\|\xi_R\otimes\sigma_B)-r|_+\bigr\}.
\end{split}
\end{equation}
\end{lemma}
\begin{proof}
	For $0<\alpha<1$ and positive semidefinite operators $X,Y$ on Hilbert 
	space $\mathcal H$, the log-Euclidean variational formula
	\cite[Theorem~3.6]{MO17} reads
	\[
	-\log\tr 2^{\alpha\log X+(1-\alpha)\log Y}
	=\min_{\xi\in\Sset_X(\mathcal H)}
	\bigl\{\alpha D(\xi\|X)+(1-\alpha)D(\xi\|Y)\bigr\},
	\]
	where the trace exponential is defined by regularization if $X$ or $Y$
	is singular.
	
	On $\supp\rho_R\otimes\supp\sigma_B$, take $X=\rho$ and
	$(1-\alpha)\log Y
	=\alpha\log\rho_R+(1-2\alpha)\log\eta_R+(1-\alpha)\log\sigma_B$.
	Then $\alpha\log X+(1-\alpha)\log Y=K$, and hence
	\begin{align*}
		-\frac1\alpha\log\tr 2^K
		&=\min_{\xi_{RB}\in\Sset_\rho(RB)}
		\left\{D(\xi_{RB}\|\rho)
		+\frac{1-\alpha}{\alpha}D(\xi_{RB}\|Y)\right\}\\
		&=\min_{\xi_{RB}\in\Sset_\rho(RB)}
		\biggl\{D(\xi_{RB}\|\rho)+D(\xi_R\|\rho_R)
		+\frac{1-\alpha}{\alpha}D(\xi_{RB}\|\xi_R\otimes\sigma_B)
		-\frac{2\alpha-1}{\alpha}D(\xi_R\|\eta_R)\biggr\}.
	\end{align*}
Taking the supremum over $\eta_R$ in the defining expression
\eqref{eq:log-euclidean-information} yields
\begin{align}\label{eq:c-4}
&\frac{1-\alpha}{\alpha}
I_\alpha^{\mathrm b,\lambda}(B:R)_{\rho;\sigma_B}\nb\\
=&\sup_{\eta_R\in\Sp(R)}\min_{\xi_{RB}\in\Sset(RB)}
\biggl\{D(\xi_{RB}\|\rho)+D(\xi_R\|\rho_R)
+\frac{1-\alpha}{\alpha}D(\xi_{RB}\|\xi_R\otimes\sigma_B)
-\frac{2\alpha-1}{\alpha}D(\xi_R\|\eta_R)\biggr\}\notag\\
=&\sup_{\eta_R\in\Sp(R)}\min_{\xi_{RB}\in\Sset_\rho(RB)}
\biggl\{D(\xi_{RB}\|\rho)+D(\xi_R\|\rho_R)
+\frac{1-\alpha}{\alpha}D(\xi_{RB}\|\xi_R\otimes\sigma_B)
-\frac{2\alpha-1}{\alpha}D(\xi_R\|\eta_R)\biggr\}\notag\\
=&\min_{\xi_{RB}\in\Sset_\rho(RB)}\sup_{\eta_R\in\Sp(R)}
\biggl\{D(\xi_{RB}\|\rho)+D(\xi_R\|\rho_R)
+\frac{1-\alpha}{\alpha}D(\xi_{RB}\|\xi_R\otimes\sigma_B)
-\frac{2\alpha-1}{\alpha}D(\xi_R\|\eta_R)\biggr\}\notag\\
=&\min_{\xi_{RB}\in\Sset_\rho(RB)}
\biggl\{D(\xi_{RB}\|\rho)+D(\xi_R\|\rho_R)
+\frac{1-\alpha}{\alpha}D(\xi_{RB}\|\xi_R\otimes\sigma_B)\biggr\}\notag\\
=&\min_{\xi_{RB}\in\Sset(RB)}
\biggl\{D(\xi_{RB}\|\rho)+D(\xi_R\|\rho_R)
+\frac{1-\alpha}{\alpha}D(\xi_{RB}\|\xi_R\otimes\sigma_B)\biggr\},
\end{align}
where the third equality follows from Sion's minimax theorem~\cite{Sion58}.
Indeed, $\Sset_\rho(RB)$ is compact and convex, $\Sp(R)$ is convex,
and the objective is finite and continuous in each variable on these
domains, convex in $\xi_{RB}$, and concave in $\eta_R$.
The next equality uses $\inf_{\eta_R\in\Sp(R)}D(\xi_R\|\eta_R)=0$,
which also holds for singular $\xi_R$ by approximation with full-rank states.
Taking $\xi_{RB}=\rho_{RB}$ in~\eqref{eq:c-4} gives
\[
0\le\frac{1-\alpha}{\alpha}
I_\alpha^{\mathrm b,\lambda}(B:R)_{\rho;\sigma_B}
\le\frac{1-\alpha}{\alpha}D(\rho\|\rho_R\otimes\sigma_B)
\xrightarrow[\alpha\uparrow1]{}0,
\]
which justifies the endpoint convention and extends~\eqref{eq:LE} to $\alpha=1$.

Finally, to prove~\eqref{eq:V}, set $t=(1-\alpha)/\alpha\in[0,1]$.
Using the variational expression of $I_\alpha^{\mathrm b,\lambda}(B:R)_{\rho;\sigma_B}$, we obtain
\begin{align*}
&\max_{\alpha\in[\frac12,1]}\frac{1-\alpha}{\alpha}
\bigl[I_\alpha^{\mathrm b,\lambda}(B:R)_{\rho;\sigma_B}-r\bigr]\\
=&\max_{t\in[0,1]}\min_{\xi_{RB}\in\Sset(RB)}
\biggl\{D(\xi_{RB}\|\rho)+D(\xi_R\|\rho_R)
+t
\bigl[D(\xi_{RB}\|\xi_R\otimes\sigma_B)-r\bigr]\biggr\}\\
=&\max_{t\in[0,1]}\min_{\xi_{RB}\in\Sset_\rho(RB)}
\biggl\{D(\xi_{RB}\|\rho)+D(\xi_R\|\rho_R)
+t
\bigl[D(\xi_{RB}\|\xi_R\otimes\sigma_B)-r\bigr]\biggr\}\\
=&\min_{\xi_{RB}\in\Sset_\rho(RB)}\max_{t\in[0,1]}
\biggl\{D(\xi_{RB}\|\rho)+D(\xi_R\|\rho_R)
+t
\bigl[D(\xi_{RB}\|\xi_R\otimes\sigma_B)-r\bigr]\biggr\}\\
=&\min_{\xi_{RB}\in\Sset(RB)}
\bigl\{D(\xi_{RB}\|\rho)+D(\xi_R\|\rho_R)
+|D(\xi_{RB}\|\xi_R\otimes\sigma_B)-r|_+\bigr\} \notag\\
=&\min_{\xi_{RB}\in\Sset_\rho(RB)}
\bigl\{D(\xi_{RB}\|\rho)+D(\xi_R\|\rho_R)
+|D(\xi_{RB}\|\xi_R\otimes\sigma_B)-r|_+\bigr\}.
\end{align*}
The third equality follows again from Sion's minimax theorem:
$\Sset_\rho(RB)$ and $[0,1]$ are compact and convex, and the objective
is finite and continuous on these domains, convex in $\xi_{RB}$, and affine
in $t$. This finishes the proof.
\end{proof}

\subsection{An upper bound using the log-Euclidean expression}
In this subsection, we establish the achievability bound in terms of $I_\alpha^{\mathrm b,\lambda}(R:B)_{\rho;\sigma}$. First, Li and Yao established the following relative-entropy bound for convex splitting~\cite{LYRel24}.
\begin{lemma}\label{lem:RE}
Let $\xi_{RB}$ and $\sigma_B$ be quantum states satisfying
$\supp\xi_{RB}\subseteq\supp(\xi_R\otimes\sigma_B)$.
Set $\zeta_{RB}=\xi_R\otimes\sigma_B$, and denote by $\nu$ the number of
distinct nonzero eigenvalues of $\zeta_{RB}$. Then
\begin{equation}\label{eq:RE}
D\bigl(\cT_M^\sigma(\xi_{RB})\big\|\xi_R\otimes\sigma^{\otimes M}\bigr)
\le \min_{t\in(0,1]}
\frac{\nu^t}{t\ln 2}
\exp\left\{
-t\left(
\log M-D_{1+t}\left(\xi_{RB}\middle\|\zeta_{RB}\right)
\right)
\right\}.
\end{equation}
\end{lemma}

Since $D_{1+t}(\xi_{RB}\|\zeta_{RB})\to D(\xi_{RB}\|\zeta_{RB})$
as $t\downarrow0$, and the number of distinct nonzero eigenvalues of
$\zeta_{RB}^{\otimes n}$ grows at most polynomially in $n$,
Lemma~\ref{lem:RE} implies exponential convergence in the independent
and identically distributed setting. 
\begin{lemma}[\!\!{\cite[Lemma~31]{LY24}}]\label{lem:RE-fidelity}
Let $\rho,\sigma,\tau\in\mathcal{S}(\mathcal{H})$ be arbitrary quantum states.
Then
\begin{equation}
-\log F(\rho,\sigma)
\le D(\tau\|\rho)+D(\tau\|\sigma).
\end{equation}
\end{lemma}

\begin{lemma}\label{lem:fidelity-tools}
Let $\rho_{RB}$ and $\sigma_B$ be quantum states.
For any positive integers $G,M$, we have
\begin{equation}\label{eq:grouping}
F_{\mathrm{cs}}(\rho,\sigma,GM)
\le G F_{\mathrm{cs}}(\rho,\sigma,M).
\end{equation}
\end{lemma}

\begin{proof}
Partition the $GM$ positions into $G$ groups of size $M$, and define
\[
\tau_g
:=
\frac{1}{M}
\sum_{j=(g-1)M+1}^{gM}
\rho_{RB_j}\otimes
\bigotimes_{\substack{i\ne j}}^{GM}\sigma_{B_i},
\qquad g=1,\ldots,G.
\]
Then
\[
\cT_{GM}^{\sigma}(\rho)=\frac{1}{G}\sum_{g=1}^{G}\tau_g.
\]
Set $\omega=\rho_R\otimes\sigma^{\otimes GM}$.
By unitary invariance and multiplicativity of the fidelity, for every $g=1,\ldots,G$, we have
\[
F(\tau_g,\omega)=F_{\mathrm{cs}}(\rho,\sigma,M).
\]
For positive semidefinite operators $A_1,\ldots,A_G$, the trace-norm
triangle inequality applied to the block row operator
$[\sqrt{A_1}\ \cdots\ \sqrt{A_G}]$ gives
\[
\operatorname{Tr}\sqrt{\sum_{g=1}^{G}A_g}
\le \sum_{g=1}^{G}\operatorname{Tr}\sqrt{A_g}.
\]
Applying this inequality with $A_g=\sqrt{\omega}\tau_g\sqrt{\omega}$,
we obtain
\begin{align*}
\sqrt{F_{\mathrm{cs}}(\rho,\sigma,GM)}
=&
\frac{1}{\sqrt{G}}\,
\operatorname{Tr}
\sqrt{\sum_{g=1}^{G}\sqrt{\omega}\tau_g\sqrt{\omega}}\\
\le&
\frac{1}{\sqrt{G}}
\sum_{g=1}^{G}
\operatorname{Tr}\sqrt{\sqrt{\omega}\tau_g\sqrt{\omega}}\\
=&
\frac{1}{\sqrt{G}}
\sum_{g=1}^{G}\sqrt{F(\tau_g,\omega)}\\
=&
\sqrt{G\,F_{\mathrm{cs}}(\rho,\sigma,M)}.
\end{align*}
Squaring both sides proves~\eqref{eq:grouping}.
\end{proof}

\begin{proposition}\label{prop:auxiliary}
Let $\rho_{RB},\xi_{RB}\in\mathcal{S}(RB)$ and
$\sigma_B\in\mathcal{S}(B)$, and let $(M_n)$ be a sequence of positive
integers satisfying $n^{-1}\log M_n\to r\ge0$. Then
\begin{align}
 &\limsup_{n\to\infty}-\frac1n\log
 F_{\mathrm{cs}}(\rho^{\otimes n},\sigma^{\otimes n},M_n)
 \le D(\xi_{RB}\|\rho)+D(\xi_R\|\rho_R)
+|D(\xi_{RB}\|\xi_R\otimes\sigma)-r|_+.
 \label{eq:auxiliary}
\end{align}
\end{proposition}
\begin{proof}
If the right-hand side of~\eqref{eq:auxiliary} is infinite, the claim
is immediate. We therefore assume that $D(\xi_{RB}\|\rho)$ and
$D(\xi_{RB}\|\xi_R\otimes\sigma)$ are finite.
If $r>D(\xi_{RB}\|\xi_R\otimes\sigma)$, we have
\begin{align}
 &-\log F_{\mathrm{cs}}(\rho^{\otimes n},\sigma^{\otimes n},M_n)\nb\\
 =& -\log F\bigl(\cT_{M_n}^{\sigma^{\otimes n}}(\rho^{\otimes n}),
\rho_R^{\otimes n}\otimes(\sigma^{\otimes n})^{\otimes M_n}\bigr) \nb\\
 \le& D\bigl(\cT_{M_n}^{\sigma^{\otimes n}}(\xi_{RB}^{\otimes n})
\big\|\cT_{M_n}^{\sigma^{\otimes n}}(\rho^{\otimes n})\bigr)
 +D\bigl(\cT_{M_n}^{\sigma^{\otimes n}}(\xi_{RB}^{\otimes n})
\big\|\rho_R^{\otimes n}\otimes(\sigma^{\otimes n})^{\otimes M_n}\bigr)\nb\\
 =& D\bigl(\cT_{M_n}^{\sigma^{\otimes n}}(\xi_{RB}^{\otimes n})
\big\|\cT_{M_n}^{\sigma^{\otimes n}}(\rho^{\otimes n})\bigr)
+D\bigl(\cT_{M_n}^{\sigma^{\otimes n}}(\xi_{RB}^{\otimes n})
\big\|\xi_R^{\otimes n}\otimes(\sigma^{\otimes n})^{\otimes M_n}\bigr)
+nD(\xi_R\|\rho_R)\nb\\
 \le& nD(\xi_{RB}\|\rho)+nD(\xi_R\|\rho_R)
+D\bigl(\cT_{M_n}^{\sigma^{\otimes n}}(\xi_{RB}^{\otimes n})
\big\|\xi_R^{\otimes n}\otimes(\sigma^{\otimes n})^{\otimes M_n}\bigr)\nb\\
 =& nD(\xi_{RB}\|\rho)+nD(\xi_R\|\rho_R)+o(1),\label{eq:s-5}
\end{align}
where the first inequality follows from Lemma~\ref{lem:RE-fidelity},
the second equality uses the fact that the reference marginal of
$\cT_{M_n}^{\sigma^{\otimes n}}(\xi_{RB}^{\otimes n})$ is
$\xi_R^{\otimes n}$, the second inequality follows from data processing
and additivity of the relative entropy, and the last equality follows
from Lemma~\ref{lem:RE}. Dividing by $n$ and taking the limsup
proves~\eqref{eq:auxiliary} in this case.

Next, suppose that $r\le D(\xi_{RB}\|\xi_R\otimes\sigma)$.
For any $\delta>0$, set $u=D(\xi_{RB}\|\xi_R\otimes\sigma)+\delta$
and $G_n=\lceil 2^{nu}/M_n\rceil$. Since $u>r$, we have
$n^{-1}\log(G_nM_n)\to u$ and $n^{-1}\log G_n\to u-r$.
We obtain
\begin{align*}
 &\limsup_{n\to\infty}-\frac1n\log
F_{\mathrm{cs}}(\rho^{\otimes n},\sigma^{\otimes n},M_n)\\
 \le& \limsup_{n\to\infty}\left\{
-\frac1n\log F_{\mathrm{cs}}
(\rho^{\otimes n},\sigma^{\otimes n},G_nM_n)
+\frac1n\log G_n\right\}\\
=  &\limsup_{n\to\infty}-\frac1n\log F_{\mathrm{cs}}
(\rho^{\otimes n},\sigma^{\otimes n},G_nM_n)+u-r\\
 \le & D(\xi_{RB}\|\rho)+D(\xi_R\|\rho_R)+u-r\\
 =  &D(\xi_{RB}\|\rho)+D(\xi_R\|\rho_R)
+|D(\xi_{RB}\|\xi_R\otimes\sigma)-r|_++\delta,
\end{align*}
where the first inequality follows from Lemma~\ref{lem:fidelity-tools} and the second inequality follows from \eqref{eq:s-5}. Letting $\delta\downarrow0$ proves~\eqref{eq:auxiliary} and
completes the proof.
\end{proof}

The combination of Proposition~\ref{prop:auxiliary} and Lemma~\ref{lem:LE} yields
\begin{align}
 &\limsup_{n\to\infty}-\frac1n\log
 F_{\mathrm{cs}}(\rho^{\otimes n},\sigma^{\otimes n},M_n)
 \le \max_{\alpha\in[\frac{1}{2},1]}\frac{1-\alpha}{\alpha}
 \left\{I_\alpha^{\mathrm b,\lambda}(B:R)_{\rho;\sigma}-r\right\}.
 \label{eq:LE-achievability}
\end{align}
The remaining step is to compare the log-Euclidean and
club-sandwiched mutual information.

\subsection{Relation between the log-Euclidean and club-sandwiched mutual information}
We construct a block pinching that preserves the reference marginal and use universal states to compare the log-Euclidean and club-sandwiched quantities up to logarithmic corrections.
We also control the resulting change in convex-split fidelity by a factor independent of the number of ports.

We first recall the key properties of the universal state.
Hayashi and Tomamichel~\cite{HT16} showed that, for each system $X$
and integer $m\ge1$, there exists a universal state
$u_{X^m}\in\Sset(X^m)$ such that for every permutation-invariant
state $\tau_{X^m}\in\Sset(X^m)$
\begin{equation}\label{eq:universal-domination}
 \tau_{X^m}\le g_X(m)u_{X^m},\qquad [\tau_{X^m},u_{X^m}]=0.
\end{equation}
Applying~\eqref{eq:universal-domination} to the maximally mixed
state shows that $u_{X^m}$ has full rank. Moreover,
\begin{equation}\label{eq:universal}
 g_X(m)\le(m+1)^{|X|^2-1},\qquad
 \nu(u_{X^m})\le(m+1)^{|X|},
\end{equation}
where $\nu$ denotes the number of distinct eigenvalues.

Fix a block size $m$.
Choose $\theta=\sigma^{\otimes m}$ when the auxiliary state is
fixed to $\sigma^{\otimes n}$ and $\theta=u_{B^m}$ when it is
optimized over all states on $B^n$, and define
\begin{equation}\label{eq:block-pinch}
 \bar\rho_m=
 \bigl[(\pin{\rho_R^{\otimes m}}\circ\pin{u_{R^m}})
\otimes\pin\theta\bigr](\rho^{\otimes m}).
\end{equation}
Since $[u_{R^m},\rho_R^{\otimes m}]=0$, the two reference pinchings
commute and fix $\rho_R^{\otimes m}$. Thus
$(\bar\rho_m)_{R^m}=\rho_R^{\otimes m}$.
Each spectral pinching map can be expressed as an equally weighted mixture of unitary channels. Consequently, the channel in~\eqref{eq:block-pinch} is a uniform average of $\nu_m$ conjugations by local unitaries $U_j\otimes V_j$ satisfying
\[
[U_j,\rho_R^{\otimes m}]=[U_j,u_{R^m}]=[V_j,\theta]=0,
\]
where
\begin{equation}\label{eq:dim}
\nu_m:=\nu(\rho_R^{\otimes m})\nu(u_{R^m})\nu(\theta)
\le (m+1)^{2|R|+|B|}.
\end{equation}
For fixed subsystem dimensions $|R|$ and $|B|$, this upper bound depends only on the block size $m$.

\begin{lemma}\label{lem:pinch-comparison}
For every $\alpha\in[\frac{1}{2},1]$ along the parameter curve specified above, the construction with
$\theta=\sigma^{\otimes m}$ satisfies
\begin{equation}
\begin{split}
 \frac{1-\alpha}{\alpha}I_\alpha^{\mathrm b,\lambda}(B^m:R^m)_{\bar\rho_m;\sigma^{\otimes m}}
 \le &\frac{m(1-\alpha)}{\alpha} I_\alpha^\lambda(B:R)_{\rho;\sigma}
+\frac{2\alpha-1}{\alpha}\log g_R(m).
\end{split}
 \label{eq:pinch-fixed}
\end{equation}
The construction with $\theta=u_{B^m}$ satisfies
\begin{equation}
\begin{split}
 \frac{1-\alpha}{\alpha}I_\alpha^{\mathrm b,\lambda}(B^m:R^m)_{\bar\rho_m;u_{B^m}}
 \le &\frac{m(1-\alpha)}{\alpha} I_\alpha^{\lambda,\uparrow}(B:R)_\rho
 +\frac{2\alpha-1}{\alpha}\log g_R(m)
 +\frac{1-\alpha}{\alpha}\log g_B(m).
\end{split}
 \label{eq:pinch-opt}
\end{equation}
\end{lemma}
\begin{proof}
If $\alpha=1$, the left hand sides of \eqref{eq:pinch-fixed} and \eqref{eq:pinch-opt} are equal to $0$, so the desired result follows. Fix $\frac12<\alpha<1$ and let $\theta$ be either
$\sigma^{\otimes m}$ or $u_{B^m}$. 
Write $\mathcal S_{+,\mathrm{sym}}(R^m)$ for the full-rank
permutation-invariant states on $R^m$.

The Gibbs variational principle shows that the logarithm of the trace
in~\eqref{eq:log-euclidean-information} is convex in $\eta_{R^m}$:
it is a supremum of functions whose $\eta_{R^m}$-dependent term is
$(1-2\alpha)\tr\xi_{R^m}\log\eta_{R^m}$. Moreover, $\bar\rho_m$ is
invariant under simultaneous permutations of the $m$ copies of
$R$ and $B$, while $\rho_R^{\otimes m}$ and $\theta$ are separately
permutation invariant. Averaging $\eta_{R^m}$ over permutations therefore
cannot increase this logarithm, so its infimum may be
restricted to $\mathcal S_{+,\mathrm{sym}}(R^m)$.

Set
$L_\theta=(\rho_R^{\otimes m})^{1/2}
u_{R^m}^{\frac{1-2\alpha}{2\alpha}}
\otimes\theta^{\frac{1-\alpha}{2\alpha}}$.
Using $\eta_{R^m}\le g_R(m)u_{R^m}$ for permutation-invariant $\eta_{R^m}$, we obtain
\begin{align}
 \frac{1-\alpha}{\alpha}
 I_\alpha^{\mathrm b,\lambda}(B^m:R^m)_{\bar\rho_m;\theta}
=&-\frac1\alpha\log
 \inf_{\eta_{R^m}\in\mathcal S_{+,\mathrm{sym}}(R^m)}
 \tr 2^{\alpha(\log\bar\rho_m+\log\rho_R^{\otimes m})
 +(1-2\alpha)\log\eta_{R^m}+(1-\alpha)\log\theta}\notag\\
\le&-\frac1\alpha\log
 \tr 2^{\alpha(\log\bar\rho_m+\log\rho_R^{\otimes m})
 +(1-2\alpha)\log u_{R^m}+(1-\alpha)\log\theta}
 +\frac{2\alpha-1}{\alpha}\log g_R(m)\notag\\
=&-\frac1\alpha\log\tr(L_\theta\bar\rho_mL_\theta)^\alpha
 +\frac{2\alpha-1}{\alpha}\log g_R(m)\notag\\
\le&-\frac1\alpha\log\tr(L_\theta\rho^{\otimes m}L_\theta)^\alpha
 +\frac{2\alpha-1}{\alpha}\log g_R(m)\notag\\
=&-\log h_\alpha^\lambda(\rho^{\otimes m};u_{R^m},\theta)
 +\frac{2\alpha-1}{\alpha}\log g_R(m)\notag\\
\le&\frac{1-\alpha}{\alpha}
 I_\alpha^\lambda(B^m:R^m)_{\rho^{\otimes m};\theta}
 +\frac{2\alpha-1}{\alpha}\log g_R(m).
 \label{eq:pinch-chain}
\end{align}
Here the first inequality follows from operator monotonicity of
$\log$ and monotonicity of the trace exponential. The second
equality uses the pairwise commutation of $\bar\rho_m$,
$\rho_R^{\otimes m}$, $u_{R^m}$, and $\theta$. For the second
inequality, $L_\theta$ commutes with every unitary in the pinching
average, so $L_\theta\bar\rho_mL_\theta$ is an average of unitary
conjugates of $L_\theta\rho^{\otimes m}L_\theta$; concavity of
$A\mapsto\tr A^\alpha$ gives the claimed direction. The last
inequality follows by evaluating the infimum defining
$2^{-\frac{1-\alpha}{\alpha}I_\alpha^\lambda}$ at $\eta_{R^m}=u_{R^m}$.
For $\theta=\sigma^{\otimes m}$, additivity in
Proposition~\ref{prop:tensor} identifies the last line with the
right-hand side of~\eqref{eq:pinch-fixed}.

For the optimized problem, write $\mathcal S_{\mathrm{sym}}(B^m)$
for the permutation-invariant states on $B^m$.
By Lemma~\ref{lem:saddle}, the function
$\omega_{B^m}\mapsto\inf_{\eta_{R^m}\in\Sp(R^m)}
h_\alpha^\lambda(\rho^{\otimes m};\eta_{R^m},\omega_{B^m})$ is concave.
It is also invariant under permutations of the $m$ copies of $B$,
by simultaneous permutation invariance of $\rho^{\otimes m}$
and a corresponding change of variable in $\eta_{R^m}$.
Hence its supremum may be restricted to
$\mathcal S_{\mathrm{sym}}(B^m)$.
For each such $\omega_{B^m}$, the operator bound
in~\eqref{eq:universal-domination} and the L\"owner--Heinz inequality give
$\omega_{B^m}^{\frac{1-\alpha}{\alpha}}
\le g_B(m)^{\frac{1-\alpha}{\alpha}}
u_{B^m}^{\frac{1-\alpha}{\alpha}}$.
The monotonicity of the trace power imply
$h_\alpha^\lambda(\rho^{\otimes m};\eta_{R^m},\omega_{B^m})
\le g_B(m)^{\frac{1-\alpha}{\alpha}}
h_\alpha^\lambda(\rho^{\otimes m};\eta_{R^m},u_{B^m})$
for every full-rank $\eta_{R^m}$.
Consequently,
\begin{align*}
 &\frac{1-\alpha}{\alpha}
 I_\alpha^{\mathrm b,\lambda}(B^m:R^m)_{\bar\rho_m;u_{B^m}}\\
\le&\frac{1-\alpha}{\alpha}
 I_\alpha^\lambda(B^m:R^m)_{\rho^{\otimes m};u_{B^m}}
 +\frac{2\alpha-1}{\alpha}\log g_R(m)\\
=&-\log\inf_{\eta_{R^m}\in\Sp(R^m)}
 h_\alpha^\lambda(\rho^{\otimes m};\eta_{R^m},u_{B^m})
 +\frac{2\alpha-1}{\alpha}\log g_R(m)\\
\le&-\log\sup_{\omega_{B^m}\in\mathcal S_{\mathrm{sym}}(B^m)}
 \inf_{\eta_{R^m}\in\Sp(R^m)}
 h_\alpha^\lambda(\rho^{\otimes m};\eta_{R^m},\omega_{B^m})
 +\frac{2\alpha-1}{\alpha}\log g_R(m)
 +\frac{1-\alpha}{\alpha}\log g_B(m)\\
=&\frac{1-\alpha}{\alpha}
 I_\alpha^{\lambda,\uparrow}(B^m:R^m)_{\rho^{\otimes m}}
 +\frac{2\alpha-1}{\alpha}\log g_R(m)
 +\frac{1-\alpha}{\alpha}\log g_B(m)\\
=&\frac{m(1-\alpha)}{\alpha}
 I_\alpha^{\lambda,\uparrow}(B:R)_\rho
 +\frac{2\alpha-1}{\alpha}\log g_R(m)
 +\frac{1-\alpha}{\alpha}\log g_B(m).
\end{align*}
The first inequality is~\eqref{eq:pinch-chain}, and the last
equality is additivity. This proves~\eqref{eq:pinch-opt}.
The case $\alpha=\frac12$ follows by letting $\alpha\downarrow\frac12$:
the log-Euclidean terms are continuous by the variational formula
in Lemma~\ref{lem:LE} on the compact effective domain, and the
club-sandwiched terms are continuous by Proposition~\ref{prop:tensor}.
\end{proof}

\begin{lemma}\label{lem:port-pinch}
For any states $\rho_{RB},\sigma_B$ and positive integers $L,M$, we have
\begin{equation}\label{eq:port-pinch}
 F_{\mathrm{cs}}(\rho^{\otimes mL},\theta^{\otimes L},M)
 \ge \nu_m^{-L}
 F_{\mathrm{cs}}(\bar\rho_m^{\otimes L},\theta^{\otimes L},M),
\end{equation}
where $\theta$ and $\bar\rho_m$ are defined in \eqref{eq:block-pinch}, and $\nu_m$ is defined in \eqref{eq:dim}.
\end{lemma}
\begin{proof}
Set
\[
\begin{aligned}
 X=&\cT_M^{\theta^{\otimes L}}(\rho^{\otimes mL}),\qquad
 \bar X=\cT_M^{\theta^{\otimes L}}(\bar\rho_m^{\otimes L}),\\
 Y=&\rho_R^{\otimes mL}\otimes(\theta^{\otimes L})^{\otimes M}.
\end{aligned}
\]
The identity $(\bar\rho_m)_{R^m}=\rho_R^{\otimes m}$ ensures
that $Y$ is the comparison state for both convex-split fidelities.
For $\mathbf j=(j_1,\ldots,j_L)\in[\nu_m]^L$, define
\[
 W_{\mathbf j}
 =\left(\bigotimes_{\ell=1}^{L}U_{j_\ell}\right)
 \otimes\left(\bigotimes_{\ell=1}^{L}V_{j_\ell}\right)^{\otimes M},
\]
where $U_j\otimes V_j$ are the local unitaries in an equally weighted mixed-unitary decomposition of the pinching map $(\pin{\rho_R^{\otimes m}}\circ\pin{u_{R^m}})\otimes\pin\theta$.
Since $U_j$ preserves $\rho_R^{\otimes m}$ and $V_j$ preserves
$\theta$, we have
\[
 \bar X=\nu_m^{-L}\sum_{\mathbf j\in[\nu_m]^L}
 W_{\mathbf j}XW_{\mathbf j}^{*},\qquad
 [W_{\mathbf j},Y]=0.
\]
Consequently,
\begin{align*}
 F_{\mathrm{cs}}(\bar\rho_m^{\otimes L},\theta^{\otimes L},M)
=&\left(\tr\sqrt{\sqrt Y\bar X\sqrt Y}\right)^2\\
=&\nu_m^{-L}\left(
 \tr\sqrt{\sum_{\mathbf j\in[\nu_m]^L}
 W_{\mathbf j}\sqrt YX\sqrt YW_{\mathbf j}^{*}}
 \right)^2\\
\le&\nu_m^{-L}\left(
 \sum_{\mathbf j\in[\nu_m]^L}
 \tr\sqrt{W_{\mathbf j}\sqrt YX\sqrt YW_{\mathbf j}^{*}}
 \right)^2\\
=&\nu_m^L\left(\tr\sqrt{\sqrt YX\sqrt Y}\right)^2\\
=&\nu_m^L F_{\mathrm{cs}}(\rho^{\otimes mL},\theta^{\otimes L},M).
\end{align*}
The inequality follows from the trace square-root subadditivity
used in Lemma~\ref{lem:fidelity-tools}, and the next equality
uses unitary invariance of the trace. Rearranging gives
\eqref{eq:port-pinch}. The number of terms in the average is $\nu_m^L$
and is independent of $M$.
\end{proof}

\subsection{Achievability for convex splitting}
We combine the log-Euclidean bound with the pinching estimates to prove achievability for both a fixed auxiliary state $\sigma_B^{\otimes n}$ and optimization over $\omega_{B^n}$.
Taking the number of blocks to infinity before letting the block size grow removes the correction terms and yields the desired club-sandwiched expressions.

\begin{proof}[Achievability part of Theorem~\ref{thm:cs}]
We first prove achievability for the fixed auxiliary state
$\sigma^{\otimes n}$. Fix $m\ge1$ and
let $\bar\rho_m$ be the state defined in~\eqref{eq:block-pinch}
with $\theta=\sigma^{\otimes m}$. Write $n=mL-\ell$, where
$0\le\ell<m$. For each fixed $\ell$, since $n^{-1}\log M_n\to r$ as $n\to\infty$, we have
$$L^{-1}\log M_{mL-\ell}\to mr \text{\, as $L\to\infty$}.$$
We obtain
\begin{align}
 &\limsup_{n\to\infty}-\frac1n\log
F_{\mathrm{cs}}(\rho^{\otimes n},\sigma^{\otimes n},M_n)\notag\\
\le&\max_{\ell\in\{0,\ldots,m-1\}}\limsup_{L\to\infty}
-\frac1{mL}\log
F_{\mathrm{cs}}(\rho^{\otimes mL},\sigma^{\otimes mL},
M_{mL-\ell})\notag\\
\le&\max_{\ell\in\{0,\ldots,m-1\}}\limsup_{L\to\infty}
-\frac1{mL}\log
F_{\mathrm{cs}}(\bar\rho_m^{\otimes L},\sigma^{\otimes mL},
M_{mL-\ell})
+\frac{\log \nu_m}{m}\notag\\
\le&\frac1m\max_{\alpha\in[\frac12,1]}\frac{1-\alpha}{\alpha}
\bigl[I_\alpha^{\mathrm b,\lambda}(B^m:R^m)_{\bar\rho_m;\sigma^{\otimes m}}
 -mr\bigr]
+\frac{\log \nu_m}{m}\notag\\
\le&\max_{\alpha\in[\frac12,1]}\frac{1-\alpha}{\alpha}
\bigl[I_\alpha^\lambda(B:R)_{\rho;\sigma}-r\bigr]
+\frac{\log g_R(m)+\log \nu_m}{m},
 \label{eq:block-achievability}
\end{align}
The first inequality follows by tracing out $\ell$ copies from the
reference and from each port, using monotonicity of fidelity and
$(mL-\ell)/(mL)\to1$. The remaining inequalities follow, respectively,
from Lemma~\ref{lem:port-pinch},~\eqref{eq:LE-achievability}, and
Lemma~\ref{lem:pinch-comparison}.
Since $g_R(m)$ and $\nu_m$ grow
polynomially, letting $m\to\infty$ proves achievability for the
fixed auxiliary state $\sigma^{\otimes n}$.

To prove achievability when the auxiliary state is optimized over
all states on $B^n$, fix $m\ge1$ and choose
$\theta=u_{B^m}$ in~\eqref{eq:block-pinch}, with $\bar\rho_m$
and $\nu_m$ defined for this choice. For each $n\ge1$, write
$n=mL-\ell$, where $L=\lceil n/m\rceil$ and $0\le\ell<m$,
and choose the auxiliary state
\begin{equation}\label{eq:optimized-block-filler}
 \omega_{B^n}^{(m)}
 :=\tr_{B_{n+1}\cdots B_{mL}}\!\left(u_{B^m}^{\otimes L}\right)
 \in\Sset(B^n).
\end{equation}
Here $B^n$ consists of the first $n$ subsystems of $B^{mL}$,
and the partial trace is omitted when $\ell=0$. This normalized
state is an admissible auxiliary state, with independent copies used in all ports.
Tracing out the last $\ell$ reference copies and the last $\ell$
copies of $B$ in every port maps the two states defining
$F_{\mathrm{cs}}(\rho^{\otimes mL},u_{B^m}^{\otimes L},M_n)$
to those defining
$F_{\mathrm{cs}}(\rho^{\otimes n},\omega_{B^n}^{(m)},M_n)$.
Fidelity monotonicity therefore compares the two blocklengths.

For every fixed $\ell$, we again have
$L^{-1}\log M_{mL-\ell}\to mr$. Moreover, $u_{B^m}$ has full rank
and $(\bar\rho_m)_{R^m}=\rho_R^{\otimes m}$, so the support
condition in~\eqref{eq:LE-achievability} holds for the block
source $\bar\rho_m$ and auxiliary state $u_{B^m}$. Consequently,
\begin{align}
 &\limsup_{n\to\infty}-\frac1n\log
\sup_{\omega_{B^n}\in\Sset(B^n)}
F_{\mathrm{cs}}(\rho^{\otimes n},\omega_{B^n},M_n)\notag\\
 \le&\limsup_{n\to\infty}-\frac1n\log
F_{\mathrm{cs}}(\rho^{\otimes n},\omega_{B^n}^{(m)},M_n)\notag\\
 \le&\max_{\ell\in\{0,\ldots,m-1\}}\limsup_{L\to\infty}
-\frac1{mL}\log
F_{\mathrm{cs}}(\rho^{\otimes mL},u_{B^m}^{\otimes L},
M_{mL-\ell})\notag\\
 \le&\max_{\ell\in\{0,\ldots,m-1\}}\limsup_{L\to\infty}
-\frac1{mL}\log
F_{\mathrm{cs}}(\bar\rho_m^{\otimes L},u_{B^m}^{\otimes L},
M_{mL-\ell})
+\frac{\log \nu_m}{m}\notag\\
 \le&\frac1m\max_{\alpha\in[\frac12,1]}\frac{1-\alpha}{\alpha}
\bigl[I_\alpha^{\mathrm b,\lambda}(B^m:R^m)_{\bar\rho_m;u_{B^m}}
 -mr\bigr]
+\frac{\log \nu_m}{m}\notag\\
 \le&\max_{\alpha\in[\frac12,1]}\frac{1-\alpha}{\alpha}
\bigl[I_\alpha^{\lambda,\uparrow}(B:R)_\rho-r\bigr]
+\frac{\log g_R(m)+\log g_B(m)+\log \nu_m}{m}.
 \label{eq:block-achievability-opt}
\end{align}
The first inequality uses the admissibility of
$\omega_{B^n}^{(m)}$. The second follows from the partial-trace
comparison above, $(mL-\ell)/(mL)\to1$, and the decomposition
of the blocklengths into the $m$ residue classes. The third
inequality is Lemma~\ref{lem:port-pinch}, and the fourth applies
\eqref{eq:LE-achievability} at block rate $mr$. For the last
inequality, use~\eqref{eq:pinch-opt} and
$0\le(2\alpha-1)/\alpha,(1-\alpha)/\alpha\le1$ to bound the
correction uniformly in $\alpha$. By~\eqref{eq:universal}
and~\eqref{eq:dim},
\[
 \frac{\log g_R(m)+\log g_B(m)+\log \nu_m}{m}
 =O\!\left(\frac{\log(m+1)}{m}\right)
 \xrightarrow[m\to\infty]{}0.
\]
Since the left-hand side of~\eqref{eq:block-achievability-opt}
is independent of $m$, letting $m\to\infty$ after the
blocklength limit proves achievability with optimization over
$\omega_{B^n}$.
\end{proof}

\subsection{Achievability for state splitting}
We use the convex-split construction of entanglement-assisted state splitting~\cite{ADJ17,RMT23} to transfer the preceding achievability bound without increasing the purified-distance error.
We also record the marginal and operator constraints satisfied by the protocol output, which will be used in the converse and partial-smoothing arguments.

\begin{lemma}
\label{lem:uhlmann}
For every state $\sigma_B$ and positive integers $M,d$
satisfying $M\le d^2$, we have
\begin{equation}\label{eq:uhlmann-bound}
F_{\mathrm{sp}}(\psi_{RAB},d)
\ge F_{\mathrm{cs}}(\psi_{RB},\sigma,M).
\end{equation}
The quantum protocol attaining this fidelity lower bound has an output
marginal $\tau_{RB}$ satisfying
\begin{equation}\label{eq:port-cap}
\tau_R=\psi_R,
\qquad
\tau_{RB}\le M\psi_R\otimes\sigma_B.
\end{equation}
\end{lemma}

\begin{proof}
We follow the ideal-protocol construction of
Anshu, Devabathini, and Jain~\cite{ADJ17}.
Write $B^M=B_1\cdots B_M$ and $C^M=C_1\cdots C_M$.

Choose a register $K$ large enough that $\sigma_B$ admits
a purification $\ket\varphi_{CB}$ with
$C=A_0K$ and $A_0\cong A$.
For each port, write $C_i=A_iK_i$, where $A_i\cong A$.
Define
\[
\begin{aligned}
X_{RB^M}
=&
\frac1M\sum_{j=1}^M
\psi_{RB_j}\otimes\bigotimes_{i\ne j}\sigma_{B_i},\quad
Y_{RB^M}
=
\psi_R\otimes\sigma^{\otimes M}.
\end{aligned}
\]
Here $\psi_{RB_j}$ denotes $\psi_{RB}$ with $B$ relabeled
as $B_j$. By definition,
\[
F(X,Y)=F_{\mathrm{cs}}(\psi_{RB},\sigma,M).
\]

\medskip
\noindent\emph{The ideal protocol.}
Consider the following purification of $X$:
\begin{equation}\label{eq:port-purification}
\ket\chi
=
\frac1{\sqrt M}\sum_{j=1}^M
\ket j_J
\ket\psi_{RA_jB_j}
\ket0_{K_j}
\bigotimes_{i\ne j}\ket\varphi_{C_iB_i}.
\end{equation}
Alice holds $JC^M$, and Bob holds $B^M$.
Tracing out $J$ removes the cross terms between distinct
values of $j$. Tracing out $C^M$ in the $j$th diagonal
term leaves $\psi_{RB_j}$ at port $j$ and $\sigma$ at
every other port. Thus the marginal on $RB^M$ is $X$.

Suppose first that the parties share $\ket\chi$. For superdense coding,
they also share an independent maximally entangled state $\ket{\Phi_d}_{QT}$
of Schmidt rank $d$, with $Q$ at Alice and $T$ at Bob.
Define the ideal protocol $\mathcal P_1$ as follows:
\begin{enumerate}
\item Alice measures $J$ in the basis $\{\ket j\}_{j=1}^M$.
Since $M\le d^2$, choose $M$ distinct Weyl unitaries $W_j$ on $Q$.
On outcome $j$, Alice applies $W_j$ to $Q$ and sends $Q$ to Bob.
\item The states $(W_j\otimes I_T)\ket{\Phi_d}$ are orthogonal, so Bob
recovers $j$ exactly by measuring $QT$. No other message is sent.
\item Alice swaps $C_j$ with $C_1$, and Bob swaps $B_j$ with $B_1$.
They retain $A_1$ and $B_1$, respectively, and discard the remaining registers.
\end{enumerate}
Conditional on outcome $j$, the state of the source and port registers before the swaps is
\[
\ket\psi_{RA_jB_j}\ket0_{K_j}
\bigotimes_{i\ne j}\ket\varphi_{C_iB_i}.
\]
The swaps place the target state on $RA_1B_1$.
Consequently, $\mathcal P_1$ outputs
$\psi_{RA_1B_1}$ exactly for every outcome.

Let $\Lambda$ denote the channel that appends $\Phi_d$, implements the
above steps, and discards any additional local auxiliary registers. In particular,
\[
\Lambda(\chi)=\psi_{RA_1B_1}.
\]

\medskip
\noindent\emph{The actual protocol.}
Before appending the independent dense-coding pair, the available state is
\[
\ket\Xi
=
\ket\psi_{RAB}
\bigotimes_{i=1}^M\ket\varphi_{C_iB_i},
\]
where Alice holds $ABC^M$ and Bob holds $B^M$.
The preshared resource is independent of the source.
Hence the marginal of $\Xi$ on $RB^M$ is $Y$.

Append a sufficiently large pure auxiliary register $E$
at Alice to the ideal purification, and put
\[
\ket{\widehat\chi}=\ket\chi\otimes\ket0_E.
\]
By Uhlmann's theorem~\cite{Uhlmann76}, there exists a
purification $\ket{\Xi'}$ of $Y$ on the same systems as
$\ket{\widehat\chi}$ such that
\[
|\langle\widehat\chi|\Xi'\rangle|^2
=
F(X,Y).
\]
Moreover, $\ket\Xi$ and $\ket{\Xi'}$ purify the same
state $Y$. With $E$ chosen sufficiently large, the
equivalence of purifications therefore gives an isometry
\[
V:ABC^M\longrightarrow JC^ME
\]
acting only on Alice's registers and satisfying
\[
(\id_{RB^M}\otimes V)\ket\Xi=\ket{\Xi'}.
\]
In particular, this encoding leaves the actual marginal
on $RB^M$ equal to $Y$.

In the actual protocol $\mathcal P$, Alice applies $V$ to $\ket\Xi$.
The parties then apply the same channel $\Lambda$ to $\Xi'$,
using the same independent dense-coding resource. Let
$\omega_{RA_1B_1}=\Lambda(\Xi')$ be the output. Since
$\Lambda(\widehat\chi)=\psi_{RA_1B_1}$, monotonicity of
fidelity gives
\[
\begin{aligned}
F(\omega_{RA_1B_1},\psi_{RA_1B_1})
=&
F\bigl(\Lambda(\Xi'),\Lambda(\widehat\chi)\bigr)
 \ge F(\Xi',\widehat\chi)
=F(X,Y)
=F_{\mathrm{cs}}(\psi_{RB},\sigma,M).
\end{aligned}
\]
The only system transmitted is $Q$, of dimension $d$. Hence $\mathcal P$
is admissible for $F_{\mathrm{sp}}(\psi_{RAB},d)$, and the last display
proves~\eqref{eq:uhlmann-bound}.

\medskip
\noindent\emph{The output constraints.}
Let $\zeta_j$ be the subnormalized post-measurement state on $RB^M$
after Alice measures $J$ and obtains $j$, before Bob
performs his conditional swap. Its trace includes the
probability of that outcome, which need not equal $1/M$.

Alice's encoding and measurement, with the outcome
ignored, leave the marginal on $RB^M$ unchanged. Hence
\[
\sum_{j=1}^M\zeta_j=Y,
\qquad
0\le\zeta_j\le Y.
\]
Bob's swap followed by discarding $B_2,\ldots,B_M$
is equivalent to retaining the original port $B_j$.
After identifying that port with the output register $B$,
let $\xi_j$ denote the resulting subnormalized conditional state.
Order preservation under partial trace gives
\[
\xi_j\le\psi_R\otimes\sigma_B,
\]
because the marginal of $Y$ on $RB_j$ is
$\psi_R\otimes\sigma_{B_j}$.

After identifying $B_1$ with $B$, let $\tau_{RB}$ be
the marginal of $\omega_{RA_1B_1}$ obtained by tracing
out $A_1$. Summing the subnormalized output branches,
we obtain
\[
\tau_{RB}
=
\sum_{j=1}^M\xi_j
\le M\psi_R\otimes\sigma_B.
\]
The entire protocol is trace preserving and acts
trivially on $R$, so $\tau_R=\psi_R$.
This proves \eqref{eq:port-cap}.
\end{proof}

\begin{proof}[Achievability part of Theorem~\ref{thm:main}]
Fix a quantum communication rate $q\ge0$. Applying
Lemma~\ref{lem:uhlmann} with $\lfloor2^{nq}\rfloor^2$ ports
and optimizing over $\omega_{B^n}\in\Sset(B^n)$ gives
\begin{align*}
 \limsup_{n\to\infty}-\frac1n\log
F_{\mathrm{sp}}(\psi^{\otimes n},\lfloor2^{nq}\rfloor)
 \le&\limsup_{n\to\infty}-\frac1n\log
\sup_{\omega_{B^n}\in\Sset(B^n)}
F_{\mathrm{cs}}(\psi_{RB}^{\otimes n},\omega_{B^n},
\lfloor2^{nq}\rfloor^2)\\
 \le&\max_{\alpha\in[\frac12,1]}\frac{1-\alpha}{\alpha}
\bigl[I_\alpha^{\lambda,\uparrow}(B:R)_{\psi_{RB}}-2q\bigr],
\end{align*}
where the last inequality is the convex-split achievability bound
proved above, since $n^{-1}\log\lfloor2^{nq}\rfloor^2\to2q$ as $n\to\infty$.
This includes $q=0$, for which $d=M=1$ and no communication is needed.
\end{proof}

\section{Proof of the Optimality Part}
\label{sec:converse}
We prove the matching optimality bounds using a fidelity inequality
for states with a fixed reference marginal. We first apply it to
state splitting, then use the protocol construction of
Section~\ref{sec:achievability} to obtain the convex-split converse.

\subsection{A one-shot fidelity bound under a marginal constraint}
We establish a fidelity bound for positive operators satisfying a constraint on the reference marginal and an upper bound by a product operator.
The proof combines the Schatten H\"older and Araki--Lieb--Thirring inequalities to express the bound in terms of the club-sandwiched mutual information.

\begin{lemma}
\label{lem:cap}
Let \(\tau_{RB}\in\mathcal S_{\leq}(RB)\) satisfy
\begin{equation}\label{eq:cap}
\begin{aligned}
 \tau_R\le &\rho_R,\quad
 \tau_{RB}\le 2^r\rho_R\otimes\sigma_B
\end{aligned}
\end{equation}
for a state $\sigma_B$. For $\frac{1}{2}\le\alpha<1$, we have
\begin{equation}\label{eq:cap-bound}
\begin{split}
 F(\rho,\tau)
 \le 2^{-\frac{1-\alpha}{\alpha}[ I_\alpha^\lambda(B:R)_{\rho;\sigma_B}-r]}
 \le 2^{-\frac{1-\alpha}{\alpha}[ I_\alpha^{\lambda,\uparrow}(B:R)_\rho-r]}.
\end{split}
\end{equation}
If $\supp\rho_B\subseteq\supp\sigma_B$, both bounds extend
to $\alpha=1$ by continuity.
\end{lemma}
\begin{proof}
Restrict $R$ to $\supp\rho_R$, where
$\rho_R$ is invertible. First, we assume $\frac{1}{2}<\alpha<1$ and $\sigma_B>0$. For an arbitrary $\eta_R\in\Sp(R)$, set
\[
 C:=(\rho_R^{-\frac{1}{2}}\otimes\sigma_B^{-\frac{1}{2}})
\tau(\rho_R^{-\frac{1}{2}}\otimes\sigma_B^{-\frac{1}{2}}).
\]
Equation~\eqref{eq:cap} gives $0\le C\le2^rI$. Cyclicity of trace and then the marginal
constraint give
\begin{equation}\label{eq:C-trace}
\begin{split}
 \tr[(\eta_R\otimes\sigma_B)C]
 = &\tr[\eta_R\rho_R^{-\frac{1}{2}}\tau_R\rho_R^{-\frac{1}{2}}]
 \le \tr\eta_R=1.
\end{split}
\end{equation}
Here the last inequality follows from
$\rho_R^{-\frac{1}{2}}\tau_R\rho_R^{-\frac{1}{2}}\le I$ and $\eta_R\ge0$.
Using the Schatten H\"older inequality with conjugate exponents
$2\alpha$ and $\frac{2\alpha}{2\alpha-1}$, we have
\begin{align}
 F(\rho,\tau)=&\|\sqrt\rho\sqrt\tau\|_1^2 \notag\\
 =& \left\|\sqrt\rho
(\sqrt{\rho_R}\eta_R^{\frac{1-2\alpha}{2\alpha}}\otimes\sigma_B^{\frac{1-\alpha}{2\alpha}})
(\eta_R^{\frac{2\alpha-1}{2\alpha}}\rho_R^{-\frac{1}{2}}\otimes\sigma_B^{\frac{\alpha-1}{2\alpha}})
\sqrt\tau\right\|_1^2 \notag\\
\leq& \left\|\sqrt\rho
(\sqrt{\rho_R}\eta_R^{\frac{1-2\alpha}{2\alpha}}\otimes\sigma_B^{\frac{1-\alpha}{2\alpha}}) \right\|_{2\alpha}^{2} \cdot \left\|
(\eta_R^{\frac{2\alpha-1}{2\alpha}}\rho_R^{-\frac{1}{2}}\otimes\sigma_B^{\frac{\alpha-1}{2\alpha}})
\sqrt\tau\right\|_{\frac{2\alpha}{2\alpha-1}}^2 \notag\\
=&h_\alpha^\lambda(\rho;\eta_R,\sigma_B)
\left\{\tr\left[
 (\eta_R\otimes\sigma_B)^{\frac{2\alpha-1}{2\alpha}}
 C(\eta_R\otimes\sigma_B)^{\frac{2\alpha-1}{2\alpha}}
 \right]^{\frac{\alpha}{2\alpha-1}}\right\}^{\frac{2\alpha-1}{\alpha}}.\label{eq:c-1}
\end{align}
Since $\frac{\alpha}{2\alpha-1}>1$, applying the Araki--Lieb--Thirring
inequality~\cite{Araki90}, we obtain
\begin{align}
\tr\left[
 (\eta_R\otimes\sigma_B)^{\frac{2\alpha-1}{2\alpha}}
 C(\eta_R\otimes\sigma_B)^{\frac{2\alpha-1}{2\alpha}}
 \right]^{\frac{\alpha}{2\alpha-1}}
 \le &\tr(\eta_R\otimes\sigma_B)C^{\frac{\alpha}{2\alpha-1}}\notag\\
 \le &2^{\frac{r(1-\alpha)}{2\alpha-1}}\tr[(\eta_R\otimes\sigma_B)C]\notag\\
 \le &2^{\frac{r(1-\alpha)}{2\alpha-1}},\label{eq:ALT}
\end{align}
where the second inequality follows from $0\le C\le2^rI$. The last inequality
is~\eqref{eq:C-trace}. Combining \eqref{eq:c-1} and \eqref{eq:ALT}, we have
\[
 F(\rho,\tau)\le2^{\frac{r(1-\alpha)}{\alpha}}h_\alpha^\lambda(\rho;\eta_R,\sigma_B).
\]
This holds for every full-rank $\eta_R$. Therefore,
\begin{equation}
F(\rho,\tau)
 \le 2^{-\frac{1-\alpha}{\alpha}[ I_\alpha^\lambda(B:R)_{\rho;\sigma_B}-r]}
 \le 2^{-\frac{1-\alpha}{\alpha}[ I_\alpha^{\lambda,\uparrow}(B:R)_\rho-r]}.
\end{equation}

For singular $\sigma_B$, use the full-rank state
$\sigma_{B,\varepsilon}=(1-\varepsilon)\sigma_B+\varepsilon\pi_B$,
where $0<\varepsilon<1$. The inequality
$\sigma_{B,\varepsilon}\ge(1-\varepsilon)\sigma_B$ implies
\[
 \tau\le\frac{2^r}{1-\varepsilon}\rho_R\otimes\sigma_{B,\varepsilon}.
\]
The argument for full-rank $\sigma_B$ thus applies with the constant
$2^r/(1-\varepsilon)$. We have
\[
 F(\rho,\tau)\le
 2^{\frac{r(1-\alpha)}{\alpha}}(1-\varepsilon)^{-\frac{1-\alpha}{\alpha}}
 h_\alpha^\lambda(\rho;\eta_R,\sigma_{B,\varepsilon}).
\]
For fixed full-rank $\eta_R$, positive powers of $\sigma_{B,\varepsilon}$
and the Schatten norm are continuous as $\varepsilon\downarrow0$.
Taking this limit first, and the infimum over $\eta_R$ afterwards,
proves the claim without interchanging a limit and an optimization.

For the case $\alpha=\frac{1}{2}$, the operator
monotonicity of the square root yields
\[
 \tr\sqrt{\sqrt\rho\tau\sqrt\rho}
 \le2^{r/2}\tr\sqrt{\sqrt\rho
(\rho_R\otimes\sigma_B)\sqrt\rho}.
\]
This implies the desired result. For the case $\alpha=1$, the marginal constraint implies $\tr\tau\le1$,
and Schatten H\"older gives
$F(\rho,\tau)\le(\tr\rho)(\tr\tau)\le1$. We finish the proof.
\end{proof}

\subsection{One-shot converse bound for state splitting}
We show that the dimension of the transmitted quantum register imposes an operator bound on the protocol output, to which the preceding fidelity inequality applies.
Applying the same inequality to the output of the convex-split protocol also gives the corresponding converse bound for convex splitting.

\begin{proposition}
\label{prop:communication}
For every integer $d\ge1$ and $\alpha\in[\frac{1}{2},1]$, we have
\begin{equation}\label{eq:sp-converse}
 F_{\mathrm{sp}}(\psi,d)
 \le 2^{-\frac{1-\alpha}{\alpha}[ I_\alpha^{\lambda,\uparrow}(B:R)_{\psi_{RB}}-2\log d]}.
\end{equation}
\end{proposition}
\begin{proof}
For $\alpha=1$, the claim follows from $F_{\mathrm{sp}}(\psi,d)\le1$.
It remains to consider $\frac12\le\alpha<1$. Let $T$ be Bob's initial
register and $\phi_T$
its state. The resource is independent of the source, so the initial
marginal on $RT$ is $\psi_R\otimes\phi_T$. We write $\Omega$ for
the state before Bob's decoding and $\omega_{RAB}$ for the final
output. Since the protocol acts trivially on $R$ and is trace
preserving, we have $\omega_R=\psi_R$.

Suppose Alice sends a register $Q$ with $|Q|\le d$. Her encoding
acts only on her own systems. Tracing out all its outputs therefore
leaves the marginal on $RT$ unchanged, i.e.,
\[
 \Omega_{RT}=\psi_R\otimes\phi_T.
\]
The joint state $\Omega_{RTQ}$ can contain correlations between
the message and the reference.

To bound the correlations carried by $Q$, choose any orthonormal
basis $(\ket j)_j$ of $Q$ and let
$\xi_{jj}=(I_X\otimes\bra j)\xi_{XQ}(I_X\otimes\ket j)$.
Pinching in these $|Q|$ mutually orthogonal subspaces gives
\begin{equation}\label{eq:dimension-bound}
 \xi_{XQ}\le |Q|\sum_j\xi_{jj}\otimes\ket j\bra j
\le |Q|\,\xi_X\otimes I_Q.
\end{equation}
For the second inequality, every diagonal block is positive and
$\xi_{jj}\le\sum_k\xi_{kk}=\xi_X$.
Applying~\eqref{eq:dimension-bound} with $X=RT$ yields
\begin{align*}
 \Omega_{RTQ}
 \le &|Q|\,\psi_R\otimes\phi_T\otimes I_Q
 = |Q|^2\psi_R\otimes\phi_T\otimes\pi_Q.
\end{align*}
Let $\mathcal D:TQ\to B$ be Bob's decoding channel and set
$\sigma_B=\mathcal D(\phi_T\otimes\pi_Q)$. Positivity of
$\id_R\otimes \,\mathcal D$ gives
\begin{align*}
 \omega_{RB}
 = &(\id_R\otimes\mathcal D)(\Omega_{RTQ})
 \le |Q|^2\psi_R\otimes\sigma_B
 \le d^2\psi_R\otimes\sigma_B.
\end{align*}
Together with $\omega_R=\psi_R$, this is precisely the hypothesis
of Lemma~\ref{lem:cap} with $r=2\log d$. Monotonicity of fidelity
under tracing out Alice's final system consequently gives
\begin{align*}
 F(\psi_{RAB},\omega_{RAB})
 \le &F(\psi_{RB},\omega_{RB})
 \\\le &2^{-\frac{1-\alpha}{\alpha}[ I_\alpha^\lambda(B:R)_{\psi_{RB};\sigma_B}-2\log d]}
 \le 2^{-\frac{1-\alpha}{\alpha}[ I_\alpha^{\lambda,\uparrow}(B:R)_{\psi_{RB}}-2\log d]}.
\end{align*}
The final bound is independent of the encoding, decoding, and
preshared resource, including its dimension. Taking the supremum
over all admissible protocols proves~\eqref{eq:sp-converse}.
\end{proof}

We use the protocol construction of Lemma~\ref{lem:uhlmann}.
For any $\rho_{RB}$, port count $M$, and auxiliary state $\sigma_B$,
apply the lemma to a purification of $\rho_{RB}$ with
$d=\lceil\sqrt M\rceil$. Its output satisfies~\eqref{eq:port-cap}
with this same $\sigma_B$ and the exact factor $M$. Tracing out
Alice's output preserves the fidelity lower bound, so
Lemma~\ref{lem:cap} gives
\begin{equation}\label{eq:cs-converse}
\begin{split}
 F_{\mathrm{cs}}(\rho,\sigma,M)
 \le &2^{-\frac{1-\alpha}{\alpha}[ I_\alpha^\lambda(B:R)_{\rho;\sigma}-\log M]}
 \le 2^{-\frac{1-\alpha}{\alpha}[ I_\alpha^{\lambda,\uparrow}(B:R)_\rho-\log M]}.
\end{split}
\end{equation}

\subsection{Optimality Parts}
We apply the one-shot converse bounds to tensor-power sources and use additivity of the club-sandwiched mutual information to obtain asymptotic lower bounds on the strong converse exponents.
Optimizing over the R\'enyi parameter gives bounds that match the achievability results for state splitting and convex splitting.

\textit{Quantum state splitting:} Using Proposition~\ref{prop:communication}, we obtain that for any $\alpha\in[\frac{1}{2},1]$
\begin{align}\label{eq:sp-converse-n}
F_{\mathrm{sp}}(\psi_{RAB}^{\otimes n},\lfloor2^{nq}\rfloor)
\le&2^{-\frac{1-\alpha}{\alpha}[I_\alpha^{\lambda,\uparrow}(B^n:R^n)_{\psi_{RB}^{\otimes n}}-2nq]}
= 2^{-n\frac{1-\alpha}{\alpha}[I_\alpha^{\lambda,\uparrow}(B:R)_{\psi_{RB}}-2q]},
\end{align}
where the equality follows from the additivity of $I_\alpha^{\lambda,\uparrow}(B:R)_{\psi_{RB}}$ (cf. Proposition~\ref{prop:tensor}). Since \eqref{eq:sp-converse-n} holds for any $\alpha\in[\frac{1}{2},1]$, we get
\begin{equation}\label{eq:converse-liminf}
\begin{aligned}
 &\liminf_{n\to\infty}-\frac1n\log
 F_{\mathrm{sp}}(\psi^{\otimes n},\lfloor2^{nq}\rfloor)
 \ge \max_{\alpha\in[\frac{1}{2},1]}\frac{1-\alpha}{\alpha}
 \bigl[ I_\alpha^{\lambda,\uparrow}(B:R)_{\psi_{RB}}-2q\bigr].
\end{aligned}
\end{equation}

\textit{Quantum Convex splitting.} Using \eqref{eq:cs-converse}, we have that for any $\alpha\in[\frac{1}{2},1]$
\begin{align}\label{eq:c-2}
 F_{\mathrm{cs}}(\rho^{\otimes n},\sigma^{\otimes n},\lfloor2^{nr}\rfloor)
 \le& 2^{-\frac{1-\alpha}{\alpha}\left[ I_\alpha^{\lambda}(B^n:R^n)_{\rho_{RB}^{\otimes n};\sigma_B^{\otimes n}}-nr\right]} 
  =2^{-n\frac{1-\alpha}{\alpha}\left[ I_\alpha^{\lambda}(B:R)_{\rho;\sigma}-r\right]}
\end{align}
and
\begin{align}\label{eq:c-3}
 F_{\mathrm{cs}}(\rho^{\otimes n},\sigma_{B^n},\lfloor2^{nr}\rfloor)
\le 2^{-\frac{1-\alpha}{\alpha}\left[ I_\alpha^{\lambda,\uparrow}(B^n:R^n)_{\rho_{RB}^{\otimes n}}-nr\right]} 
=&2^{-n\frac{1-\alpha}{\alpha}\left[ I_\alpha^{\lambda,\uparrow}(B:R)_{\rho}-r\right]},
\end{align}
where the equality follows from the additivity of $I_\alpha^{\lambda}(B:R)_{\rho;\sigma}$ and $I_\alpha^{\lambda,\uparrow}(B:R)_{\rho}$ (cf. Proposition~\ref{prop:tensor}).
Since \eqref{eq:c-2} and~\eqref{eq:c-3} hold for every
$\alpha\in[\frac12,1]$, we obtain
\begin{align}
\liminf_{n\to\infty} -\frac{1}{n} \log F_{\mathrm{cs}}(\rho^{\otimes n},\sigma^{\otimes n},\lfloor2^{nr}\rfloor) \geq  \max_{\alpha\in[\frac{1}{2},1]}\frac{1-\alpha}{\alpha}
\bigl[ I_\alpha^\lambda(B:R)_{\rho;\sigma}-r\bigr], \\
\liminf_{n\to\infty} -\frac{1}{n} \log \sup_{\sigma_{B^n}\in\mathcal{S}(B^n)} F_{\mathrm{cs}}(\rho^{\otimes n},\sigma_{B^n},\lfloor2^{nr}\rfloor) \geq \max_{\alpha\in[\frac{1}{2},1]}\frac{1-\alpha}{\alpha}
\bigl[ I_\alpha^{\lambda,\uparrow}(B:R)_\rho-r\bigr].
\end{align}

The same argument, with $\log M_n$ in place of $nr$, applies to
every sequence satisfying $n^{-1}\log M_n\to r$.
Together with the achievability bounds in
Section~\ref{sec:achievability}, these inequalities complete the
proofs of Theorems~\ref{thm:cs} and~\ref{thm:main}.

\section{Application 1: Catalytic Decoupling and State Merging}\label{sec:applications}
\label{sec:decoupling}

We first define catalytic decoupling via discarding a subsystem with product comparison states and entanglement-assisted
state merging under a communication constraint. Their known one-shot equivalence with state splitting
then gives both strong converse exponents.

Catalytic decoupling was introduced by Majenz, Berta, Dupuis,
Renner, and Christandl~\cite{Majenz17}.
Here we consider catalytic decoupling via discarding a subsystem,
with the reference state fixed to the source marginal
\cite[Definition~2]{LYRel24}.
In this formulation, an independent ancilla is appended,
a unitary is applied, and a subsystem of the output is discarded
to remove correlations with the reference system.
For i.i.d. copies of $\rho_{RB}$, the minimum asymptotic cost
of reliable decoupling, measured by the logarithm of the
discarded dimension per copy, is
$\tfrac12 I(R:B)_\rho$~\cite{Majenz17,LYRel24}.

\begin{definition}[Catalytic decoupling via discarding a subsystem]
\label{def:catalytic-decoupling}
Let $\rho_{RB}$ be a quantum state and let $d\ge1$ be an integer.
The protocol aims to decouple quantum information in system $B$ from system $R$ with assistance of a catalytic system $T$.
\begin{enumerate}
\item Alice holds a quantum register $B$ and a catalytic register $T$, and Eve holds a quantum register $R$. Alice is free to choose a state $\tau_T$ in the catalytic system $T$. The initial joint state is $\rho_{RB}\otimes\tau_T$.
\item Alice applies a unitary $U:BT\cong CQ$, identifying the
output as a retained register $C$ and a register $Q$ to be discarded.
\item Alice discards $Q$, with $|Q|\le d$, and retains $C$.
\end{enumerate}
The resulting state on $RC$ is
\begin{equation}\label{eq:dec-output}
 \omega_{RC}
 =\tr_Q\!\left[(\id_R\otimes U)
(\rho_{RB}\otimes\tau_T)(\id_R\otimes U^*)\right].
\end{equation}
Since the operation acts only on $BT$, its reference marginal is
$\omega_R=\rho_R$. The aim is to make $C$ approximately independent
of $R$ by bringing $\omega_{RC}$ close to a product state
$\rho_R\otimes\sigma_C$, using as small a discarded dimension $d$
as possible. The reference state is fixed to the source marginal
$\rho_R$, while the normalized comparison state $\sigma_C$ is
unrestricted. We quantify the optimal performance by the squared
fidelity
\begin{equation}\label{eq:dec-fidelity}
 F_{\rm dec}(\rho,d)
 :=\sup_{\substack{\tau_T,\,U:BT\cong CQ,\,\sigma_C\\|Q|\le d}}
 \F(\omega_{RC},\rho_R\otimes\sigma_C).
\end{equation}
The supremum ranges over all such protocols and comparison states,
including arbitrary finite ancillary dimensions and normalized
states $\tau_T$. We follow the catalytic decoupling convention
of~\cite{Majenz17}: the independent ancillary state is unrestricted
and need not be returned in its original state.
\end{definition}

\begin{remark}[Alternative decoupling operations]
Besides decoupling via discarding a subsystem considered here \cite{ADHW09},
catalytic decoupling can also be implemented via projective
measurements or random unitary operations
\cite[Definitions~3 and~4]{LYRel24},\cite{HOW07},\cite{GPW05}.
Li and Yao proved that these three formulations have identical
optimal purified-distance errors after rescaling the costs
\cite[Proposition~6]{LYRel24}.
Specifically, discarding a subsystem of dimension at most $d$
has the same optimal error as applying a nonselective projective
measurement with at most $d^2$ outcomes or a uniform mixture
of at most $d^2$ unitary operations.
\end{remark}

Quantum state merging was introduced by Horodecki, Oppenheim, and
Winter to transfer a subsystem to a receiver holding quantum side
information while preserving correlations with a reference~\cite{HOW05,HOW07}.
We use the quantum communication model of~\cite{LYRel24}: the sender
transfers $B$ to the party holding $A$, and preshared entanglement is
unrestricted. For i.i.d. copies of a pure source $\psi_{RAB}$, the
minimum asymptotic quantum communication rate for reliable merging
is $\tfrac12 I(R:B)_\psi$~\cite{ADHW09,LYRel24}.

\begin{definition}[Entanglement-assisted quantum state merging]
\label{def:communication-merging}
Let $\psi_{RAB}$ be a pure quantum state and let $d\ge1$ be an
integer. A protocol consists of the following steps.
\begin{enumerate}
\item Alice initially holds $B$, Bob holds $A$, and Eve holds the reference
register $R$. Alice and Bob share an arbitrary
finite-dimensional pure resource state $\Phi_{E_AE_B}$, independent
of the source, with $E_A$ at Alice and $E_B$ at Bob. The initial
state is $\psi_{RAB}\otimes\Phi_{E_AE_B}$.
\item Alice applies an encoding channel
$\mathcal E:BE_A\to CQ$, retains $C$, and sends $Q$ to Bob,
with $|Q|\le d$.
\item Bob applies a decoding channel
$\mathcal D:AQE_B\to A'B'$, where $A'\cong A$ and $B'\cong B$.
\end{enumerate}
Both channels may use and discard local ancillary systems.
The only communication is $Q$; there is no additional free
forward classical channel. The shared resource is unrestricted,
and no entanglement-rate constraint or prescribed final entangled
resource is imposed.

After Alice's retained register is traced out, the output is
\begin{equation}\label{eq:merging-output}
\begin{split}
 \omega_{RA'B'}
 = &\tr_C\Bigl[(\id_{RC}\otimes\mathcal D)
\circ(\id_{RA}\otimes\mathcal E\otimes\id_{E_B})
\bigl(\psi_{RAB}\otimes\Phi_{E_AE_B}\bigr)\Bigr].
\end{split}
\end{equation}
The aim is to reconstruct $\psi_{RA'B'}$, with both $A'$ and $B'$
at Bob, using as small a message dimension as possible. Define
the optimal squared fidelity by
\begin{equation}\label{eq:merging-fidelity}
\begin{split}
 F_{\mathrm{merg}}(\psi,d)
 := &\sup_{\substack{\Phi,\mathcal E,\mathcal D\\|Q|\le d}}
 F(\psi_{RA'B'},\omega_{RA'B'}).
\end{split}
\end{equation}
The supremum includes all finite ancillary and resource dimensions.
\end{definition}

Li and Yao showed the one-shot equivalence between quantum state merging and quantum information decoupling
in~\cite[Proposition~11, Eq.~(17)]{LYRel24}. Protocol reversal
relates state merging to state splitting~\cite[Section~III]{BCR11},
as discussed in~\cite[Lemma~32]{LY24}.
For completeness, we give the protocol-reversal argument under the
resource conventions adopted here.

\begin{proposition}\label{prop:split-dec}
Let $\psi_{RAB}$ be any purification of $\rho_{RB}$.
For every positive integer $d$, we have
\begin{align}
 F_{\mathrm{sp}}(\psi,d)
 =F_{\mathrm{merg}}(\psi,d)
 =F_{\rm dec}(\rho,d).
\end{align}
\end{proposition}
\begin{proof}
We first establish
$F_{\mathrm{sp}}(\psi,d)=F_{\mathrm{merg}}(\psi,d)$.
Fix a state-splitting protocol with shared pure resource
$\Phi_{E_AE_B}$ and message register $Q$, where $|Q|\le d$.
By adjoining pure local ancillas and retaining all environment
registers, the encoding and decoding operations admit unitary
representations
\[
 U:ABE_A\longrightarrow A'QG_A,
 \qquad
 V:QE_B\longrightarrow B'G_B.
\]
The local auxiliary spaces are enlarged as necessary, and the
additional input ancillas are absorbed into $E_A$ and $E_B$;
the message register $Q$ is unchanged. Suppressing identity operators
on unaffected registers, write
\[
 |\Omega\rangle_{RA'B'G_AG_B}
 =VU\bigl(|\psi\rangle_{RAB}\otimes|\Phi\rangle_{E_AE_B}\bigr),
 \qquad
 \omega_{RA'B'}=\tr_{G_AG_B}|\Omega\rangle\langle\Omega|.
\]
Uhlmann's
theorem~\cite{Uhlmann76} yields a normalized pure state
$|\chi\rangle_{G_AG_B}$ satisfying
\begin{equation}\label{eq:reversal-overlap}
 \left|
 \bigl(\langle\psi|_{RA'B'}\otimes\langle\chi|_{G_AG_B}\bigr)
 |\Omega\rangle
 \right|^2=F(\psi_{RA'B'},\omega_{RA'B'}).
\end{equation}

Interchanging the parties, consider the merging protocol with shared
resource $\chi_{G_AG_B}$. The sender, holding $B'G_B$, applies
$V^\dagger$, retains $E_B$, and transmits $Q$. The receiver, holding
$A'G_A$, applies $U^\dagger$ to $A'QG_A$, thereby obtaining $ABE_A$.
Before the auxiliary registers are discarded, the resulting state is
\[
 |\Omega^{\leftarrow}\rangle
 =U^\dagger V^\dagger
\bigl(|\psi\rangle_{RA'B'}\otimes|\chi\rangle_{G_AG_B}\bigr).
\]
By~\eqref{eq:reversal-overlap} and monotonicity of fidelity under
partial trace,
\begin{align*}
 &F\!\left(\psi_{RAB},
\tr_{E_AE_B}|\Omega^{\leftarrow}\rangle
\langle\Omega^{\leftarrow}|\right)
\ge
 \left|
 \bigl(\langle\psi|_{RAB}\otimes\langle\Phi|_{E_AE_B}\bigr)
 |\Omega^{\leftarrow}\rangle
 \right|^2=F(\psi_{RA'B'},\omega_{RA'B'}).
\end{align*}
This protocol transmits the same register $Q$ and has purified-distance
error no greater than that of the original splitting protocol. Taking
the supremum over splitting protocols gives
\[
 F_{\mathrm{merg}}(\psi,d)
 \ge F_{\mathrm{sp}}(\psi,d).
\]

Conversely, apply the same construction to an arbitrary merging
protocol. By Stinespring’s theorem, the local operations admit unitary realizations with suitable local ancillas. We use the environment state supplied by Uhlmann’s theorem ~\cite{Uhlmann76} as the shared resource for the reversed protocol.
The party initially holding $A'B'$ applies the inverse decoding
unitary, retains $A$, and transmits $Q$; the other party applies the
inverse encoding unitary to recover $B$. The preceding overlap
argument gives a state-splitting protocol with the same message
dimension and fidelity at least that of the merging protocol.
Taking suprema therefore proves the reverse inequality. Both
conversions are admissible because the shared pure resource is
unrestricted and no final entangled resource is prescribed.

The equality
$F_{\mathrm{merg}}(\psi,d)=F_{\rm dec}(\rho,d)$
follows from~\cite[Proposition~11, Eq.~(17)]{LYRel24}, with the
transferred subsystem identified as $B$ and the communication budget
set to $\log d$. Their decoupling comparison state has reference
state $\rho_R$, as in Definition~\ref{def:catalytic-decoupling},
and the purified-distance identity is equivalent to the fidelity
identity since $F=1-P^2$.
\end{proof}

Combining Proposition~\ref{prop:split-dec} with
Theorem~\ref{thm:main} gives the following corollary.

\begin{corollary}
\label{cor:dec-exponent}
\label{cor:merging-exponent}
Let $\rho_{RB}$ be a finite-dimensional state and let $\psi_{RAB}$
be any purification of $\rho_{RB}$. For every $q\ge0$, we have
\begin{equation}\label{eq:dec-exponent}
\begin{aligned}
 \lim_{n\to\infty}-\frac1n\log
F_{\rm dec}(\rho^{\otimes n},\lfloor2^{nq}\rfloor)
 =&\lim_{n\to\infty}-\frac1n\log
F_{\mathrm{merg}}(\psi^{\otimes n},\lfloor2^{nq}\rfloor)\\
 =&\max_{\alpha\in[\frac12,1]}\frac{1-\alpha}{\alpha}
\bigl[I_\alpha^{\lambda,\uparrow}(B:R)_\rho-2q\bigr].
\end{aligned}
\end{equation}
This common exponent is positive if and only if $2q<I(R:B)_\rho$.
\end{corollary}

\section{Application 2: Partially Smoothed Mutual Max-Information}\label{sec:smoothing}

We now determine the strong converse exponent of partially smoothed
mutual max-information in purified distance. We first define the smoothed information
measures and the minimum errors needed to attain prescribed thresholds.
The conditional min-entropy exponent will then follow as a direct
corollary of the result with a fixed auxiliary state.

\subsection{Partially smoothed information measures}

Partially smoothed information measures were introduced by Anshu,
Berta, Jain, and Tomamichel to incorporate marginal constraints into
one-shot information theory~\cite{ABJT20}. In particular, partially
smoothed mutual max-information restricts the smoothing to states with
the same reference marginal, reflecting the requirement that the
reference system remain untouched. Its asymptotic equipartition
property recovers the quantum mutual information in the i.i.d.
limit~\cite{ABJT20}.

For $\rho_{RB}\in\Sset(RB)$ and $\varepsilon\in[0,1]$, the
partially smoothed mutual max-information and conditional min-entropy
in purified distance are defined, respectively, as~\cite{ABJT20,BY25}
\begin{align}
 I_{\max}^{\varepsilon,P}(\dot R:B)_\rho
 :=&\inf_{\substack{\tau_{RB}\in\Sset(RB)\\
P(\rho_{RB},\tau_{RB})\le\varepsilon\\
\tau_R=\rho_R}}
\inf_{\omega_B\in\Sset(B)}
D_{\max}(\tau_{RB}\|\rho_R\otimes\omega_B),
\label{eq:partial-max-information}\\
 H_{\min}^{\varepsilon,P}(B|\dot R)_\rho
 :=&-\inf_{\substack{\tau_{RB}\in\Sset_{\leq}(RB)\\
P(\rho_{RB},\tau_{RB})\le\varepsilon\\
\tau_R\le\rho_R}}
D_{\max}(\tau_{RB}\|\rho_R\otimes I_B).
\label{eq:partial-min-entropy}
\end{align}
The dot on $R$ indicates the additional constraint on the reference
marginal. In the first definition, the smoothing state is normalized
and has marginal $\rho_R$. In the second, it may be subnormalized and
its marginal is bounded above by $\rho_R$.

For $r\ge0$ and $h\in\mathbb R$, define the minimum smoothing errors
under the respective information constraints by
\begin{align}
 \varepsilon^P_{\dot R:B}(\rho_{RB},r)
 :=&\min\bigl\{\varepsilon\in[0,1]:
 I_{\max}^{\varepsilon,P}(\dot R:B)_\rho\le r\bigr\}
 =\min_{\substack{\tau_{RB}\in\Sset(RB),\ \omega_B\in\Sset(B)\\
\tau_R=\rho_R,\quad
\tau_{RB}\le2^r\rho_R\otimes\omega_B}}
P(\rho_{RB},\tau_{RB}),\label{eq:smoothing-error}\\
 \varepsilon^P_{B|\dot R}(\rho_{RB},h)
 :=&\min\bigl\{\varepsilon\in[0,1]:
 H_{\min}^{\varepsilon,P}(B|\dot R)_\rho\ge h\bigr\}
 =\min_{\substack{\tau_{RB}\in\Sset_{\leq}(RB)\\
\tau_R\le\rho_R,\quad
\tau_{RB}\le2^{-h}\rho_R\otimes I_B}}
P(\rho_{RB},\tau_{RB}).\label{eq:min-entropy-error}
\end{align}
All minima are attained, since the feasible sets are nonempty and
compact, and purified distance is continuous.

For every fixed $\varepsilon\in(0,1)$, the asymptotic equipartition
property (AEP) for partially smoothed information measures~\cite{ABJT20,BY25}
gives
\begin{align*}
 \lim_{n\to\infty}\frac1n
 I_{\max}^{\varepsilon,P}(\dot R^n:B^n)_{\rho^{\otimes n}}
 =&I(R:B)_\rho,\\
 \lim_{n\to\infty}\frac1n
 H_{\min}^{\varepsilon,P}(B^n|\dot R^n)_{\rho^{\otimes n}}
 =&H(B|R)_\rho.
\end{align*}
The strong converse regimes are therefore $r<I(R:B)_\rho$ and
$h>H(B|R)_\rho$, respectively. The strong converse exponents describe
the exponential convergence of the corresponding minimum errors to
one. Berta and Yao determined both exponents in purified distance for pure
states~\cite[Theorem~5]{BY25}.
Berta, Cheng, Rubboli, and Tomamichel established the strong converse
exponent of partially smoothed conditional min-entropy~\cite[Theorem~A.1]{BCRT26}.
We determine the strong converse exponent of partially smoothed mutual
max-information in the same generality. Our result for subnormalized
smoothing with a maximally mixed auxiliary state recovers their
conditional min-entropy exponent as a direct corollary.

\subsection{Mutual max-information and smoothing with a fixed auxiliary state}
We determine the strong converse exponents of partial smoothing with optimization over the auxiliary state and with a fixed auxiliary state, and extend the results to subnormalized smoothing states.
The proof uses convex-split protocol outputs as feasible smoothing states and the one-shot fidelity inequality to establish matching converse bounds.

We also consider a prescribed state $\sigma_B\in\Sset(B)$ satisfying
$\supp\rho_B\subseteq\supp\sigma_B$. For $r\ge0$, define
\begin{equation}\label{eq:smoothing-constraints}
 \varepsilon^P_{\dot R:B}(\rho_{RB},r;\sigma_B)
 :=\min_{\substack{\tau_{RB}\in\Sset(RB)\\
\tau_R=\rho_R,\quad
\tau_{RB}\le2^r\rho_R\otimes\sigma_B}}
P(\rho_{RB},\tau_{RB}).
\end{equation}
For $r\in\mathbb R$, its subnormalized version is
\begin{equation}\label{eq:smoothing-relaxed-error}
 \varepsilon^{P,\leq}_{\dot R:B}(\rho_{RB},r;\sigma_B)
 :=\min_{\substack{\tau_{RB}\in\Sset_{\leq}(RB)\\
\tau_R\le\rho_R,\quad
\tau_{RB}\le2^r\rho_R\otimes\sigma_B}}
P(\rho_{RB},\tau_{RB}).
\end{equation}
The distinction matters for negative thresholds: the normalized
feasible set is empty when $r<0$, whereas the subnormalized one
always contains the zero operator.

\begin{theorem}\label{thm:smoothing}
For every finite-dimensional state $\rho_{RB}$ and $r\ge0$, we have 
\begin{align}
 \lim_{n\to\infty}-\frac1n\log
\bigl(1-\varepsilon^P_{\dot R^n:B^n}(\rho^{\otimes n},nr)\bigr)
 =&\max_{\alpha\in[\frac12,1]}\frac{1-\alpha}{\alpha}
\bigl[I_\alpha^{\lambda,\uparrow}(B:R)_\rho-r\bigr].
\label{eq:smoothing-opt}
 \end{align}
If $\supp\rho_B\subseteq\supp\sigma$, we also have
  \begin{align}
 \lim_{n\to\infty}-\frac1n\log
\bigl(1-\varepsilon^P_{\dot R^n:B^n}
  (\rho^{\otimes n},nr;\sigma^{\otimes n})\bigr)
 =&\max_{\alpha\in[\frac12,1]}\frac{1-\alpha}{\alpha}
\bigl[I_\alpha^\lambda(B:R)_{\rho;\sigma}-r\bigr].
\label{eq:smoothing-fixed}
\end{align}
The first exponent is positive when $r<I(R:B)_\rho$,
and the second exactly when $r<D(\rho\|\rho_R\otimes\sigma)$.
Both formulas remain valid if the smoothing state is allowed to be
subnormalized and the marginal constraint is replaced by
$\tau_{R^n}\le\rho_R^{\otimes n}$. In particular,
\begin{align}
 \lim_{n\to\infty}-\frac1n\log
\bigl(1-\varepsilon^{P,\leq}_{\dot R^n:B^n}
  (\rho^{\otimes n},nr;\sigma^{\otimes n})\bigr)
 =&\max_{\alpha\in[\frac12,1]}\frac{1-\alpha}{\alpha}
\bigl[I_\alpha^\lambda(B:R)_{\rho;\sigma}-r\bigr]
\label{eq:smoothing-relaxed}
\end{align}
holds for every $r\in\mathbb R$.
\end{theorem}

\begin{proof}
Since $P(\rho,\tau)^2=1-F(\rho,\tau)$ and
\begin{equation}\label{eq:smoothing-error-comparison}
 1-\varepsilon\le1-\varepsilon^2\le2(1-\varepsilon),
 \qquad 0\le\varepsilon\le1,
\end{equation}
it suffices to determine the exponential rates of the maximum
feasible fidelities. We first prove~\eqref{eq:smoothing-fixed}.
For achievability, apply the port-selection construction of
Lemma~\ref{lem:uhlmann} to a purification of $\rho^{\otimes n}$,
with auxiliary state $\sigma^{\otimes n}$ and $\lfloor2^{nr}\rfloor$ ports.
Its output marginal $\tau_{R^nB^n}\in\Sset(R^nB^n)$ satisfies
\begin{align*}
 \tau_{R^n}=&\rho_R^{\otimes n},\\
 \tau_{R^nB^n}
 \le&\lfloor2^{nr}\rfloor\rho_R^{\otimes n}\otimes\sigma^{\otimes n}
 \le2^{nr}\rho_R^{\otimes n}\otimes\sigma^{\otimes n},\\
 F(\rho^{\otimes n},\tau_{R^nB^n})
 \ge&F_{\mathrm{cs}}(\rho^{\otimes n},\sigma^{\otimes n},
\lfloor2^{nr}\rfloor),
\end{align*}
where the first two lines follow from~\eqref{eq:port-cap}, and the
last follows from fidelity monotonicity under the partial trace of
Alice's output. Thus this state is feasible in the optimization
defining $\varepsilon^P_{\dot R^n:B^n}
(\rho^{\otimes n},nr;\sigma^{\otimes n})$.

For optimality, Lemma~\ref{lem:cap} and Proposition~\ref{prop:tensor}
give, for every $\alpha\in[\frac12,1]$,
\begin{align}
 1-\bigl[\varepsilon^P_{\dot R^n:B^n}
(\rho^{\otimes n},nr;\sigma^{\otimes n})\bigr]^2
 =&\max_{\substack{\tau_{R^nB^n}\in\Sset(R^nB^n)\\
\tau_{R^n}=\rho_R^{\otimes n},\quad
\tau_{R^nB^n}\le2^{nr}\rho_R^{\otimes n}
  \otimes\sigma^{\otimes n}}}
F(\rho^{\otimes n},\tau_{R^nB^n})\notag\\
 \le&2^{-\frac{1-\alpha}{\alpha}
[I_\alpha^\lambda(B^n:R^n)_{\rho^{\otimes n};\sigma^{\otimes n}}-nr]}
=2^{-\frac{n(1-\alpha)}{\alpha}
[I_\alpha^\lambda(B:R)_{\rho;\sigma}-r]}.
\label{eq:smoothing-upper}
\end{align}
Combining these bounds with Theorem~\ref{thm:cs} yields
\begin{align*}
 \max_{\alpha\in[\frac12,1]}\frac{1-\alpha}{\alpha}
\bigl[I_\alpha^\lambda(B:R)_{\rho;\sigma}-r\bigr]
 =&\lim_{n\to\infty}-\frac1n\log
F_{\mathrm{cs}}(\rho^{\otimes n},\sigma^{\otimes n},
\lfloor2^{nr}\rfloor)\\
 \ge&\limsup_{n\to\infty}-\frac1n\log
\Bigl(1-\bigl[\varepsilon^P_{\dot R^n:B^n}
  (\rho^{\otimes n},nr;\sigma^{\otimes n})\bigr]^2\Bigr)\\
 \ge&\liminf_{n\to\infty}-\frac1n\log
\Bigl(1-\bigl[\varepsilon^P_{\dot R^n:B^n}
  (\rho^{\otimes n},nr;\sigma^{\otimes n})\bigr]^2\Bigr)\\
 \ge&\max_{\alpha\in[\frac12,1]}\frac{1-\alpha}{\alpha}
\bigl[I_\alpha^\lambda(B:R)_{\rho;\sigma}-r\bigr].
\end{align*}
This proves~\eqref{eq:smoothing-fixed}.
For~\eqref{eq:smoothing-opt}, optimize the port construction over all
$\omega_{B^n}\in\Sset(B^n)$ and apply~\eqref{eq:cs-opt} for achievability.
The optimized bound in Lemma~\ref{lem:cap} and additivity of
$I_\alpha^{\lambda,\uparrow}(B:R)_\rho$ give the converse.
The same chain then gives the claimed limit.
The positivity statements follow from Proposition~\ref{prop:threshold}.

If $\tau_{R^n}\le\rho_R^{\otimes n}$ is allowed, the normalized
port outputs remain feasible, and Lemma~\ref{lem:cap} still gives
the converse.
Thus the same argument proves both subnormalized formulas for
$r\ge0$. For $r<0$, the operator constraint itself implies the
marginal constraint, and monotonicity of fidelity in its second
argument gives
\begin{align*}
 1-\bigl[\varepsilon^{P,\leq}_{\dot R^n:B^n}
 (\rho^{\otimes n},nr;\sigma^{\otimes n})\bigr]^2
 =&\max_{0\le\tau_{R^nB^n}\le
2^{nr}\rho_R^{\otimes n}\otimes\sigma^{\otimes n}}
F(\rho^{\otimes n},\tau_{R^nB^n})\\
 =&F(\rho^{\otimes n},
2^{nr}\rho_R^{\otimes n}\otimes\sigma^{\otimes n})\\
 =&2^{nr}F(\rho,\rho_R\otimes\sigma)^n
  =2^{-n[I_{\frac12}^{0}(B:R)_{\rho;\sigma}-r]}.
\end{align*}
At $r=0$, the operator constraint and normalization force
$\tau_{R^nB^n}=\rho_R^{\otimes n}\otimes\sigma^{\otimes n}$;
thus~\eqref{eq:smoothing-fixed} identifies
$\max_\alpha\frac{1-\alpha}{\alpha}
I_\alpha^\lambda(B:R)_{\rho;\sigma}
=I_{\frac12}^{0}(B:R)_{\rho;\sigma}$.
Consequently, for $r<0$,
\begin{align*}
 \max_{\alpha\in[\frac12,1]}\frac{1-\alpha}{\alpha}
\bigl[I_\alpha^\lambda(B:R)_{\rho;\sigma}-r\bigr]
 \le&\max_{\alpha\in[\frac12,1]}\frac{1-\alpha}{\alpha}
I_\alpha^\lambda(B:R)_{\rho;\sigma}-r\\
 =&I_{\frac12}^{0}(B:R)_{\rho;\sigma}-r\\
 \le&\max_{\alpha\in[\frac12,1]}\frac{1-\alpha}{\alpha}
\bigl[I_\alpha^\lambda(B:R)_{\rho;\sigma}-r\bigr].
\end{align*}
Together with~\eqref{eq:smoothing-error-comparison}, this
proves~\eqref{eq:smoothing-relaxed} for all real $r$.
\end{proof}

For a pure state $\rho_{RB}$, evaluating the optimizations in
\eqref{eq:club-information-fixed}--\eqref{eq:club-information-opt}
in a Schmidt basis gives
\[
 I_\alpha^{\lambda,\uparrow}(B:R)_\rho
 =2H_\beta(R)_\rho,\qquad
 \beta=\frac{\alpha}{2\alpha-1},\qquad
 \lambda=\frac{1-2\alpha}{1-\alpha},\quad \frac12<\alpha<1,
\]
where $H_\beta(R)_\rho=(1-\beta)^{-1}\log\tr\rho_R^\beta$.
Since $(1-\alpha)/\alpha=(\beta-1)/\beta$, we obtain
\begin{align*}
 \max_{\alpha\in[\frac12,1]}\frac{1-\alpha}{\alpha}
 \bigl[I_\alpha^{\lambda,\uparrow}(B:R)_\rho-r\bigr]
 =&\sup_{\beta>1}\frac{\beta-1}{\beta}
 \bigl[2H_\beta(R)_\rho-r\bigr].
\end{align*}
The endpoints $\alpha=\frac12$ and $\alpha=1$ correspond to
$\beta\to\infty$ and $\beta\downarrow1$, respectively.
Thus~\eqref{eq:smoothing-opt} reduces to the pure-state formula of
Berta and Yao~\cite[Theorem~5, Eq.~(38)]{BY25} for $r\ge0$.

\subsection{Partially smoothed conditional min-entropy}

For the maximally mixed auxiliary state $\pi_B$, the defining constraints give
\begin{equation}\label{eq:min-entropy-fixed-comparison}
 \varepsilon^P_{B|\dot R}(\rho_{RB},h)
 =\varepsilon^{P,\leq}_{\dot R:B}
(\rho_{RB},\log|B|-h;\pi_B).
\end{equation}
Hence Theorem~\ref{thm:smoothing} immediately gives the following
corollary, which recovers the exponent
of~\cite[Theorem~A.1]{BCRT26}.

\begin{corollary}
\label{cor:partial-min-entropy}
For every finite-dimensional state $\rho_{RB}$ and $h\in\mathbb R$, we have
\begin{align}
 \lim_{n\to\infty}-\frac1n\log
\bigl(1-\varepsilon^P_{B^n|\dot R^n}(\rho^{\otimes n},nh)\bigr)
 =&\max_{\alpha\in[\frac12,1]}\frac{1-\alpha}{\alpha}
\bigl[h-\log|B|+I_\alpha^\lambda(B:R)_{\rho;\pi_B}\bigr].
\label{eq:partial-min-entropy-exponent}
\end{align}
\end{corollary}

Writing $\widetilde H_\alpha^\lambda(B|R)_\rho$ for the
club-sandwiched conditional entropy of~\cite[Eq.~(14)]{BCRT26},
the choice $\sigma_B=\pi_B$ gives, along the same parameter curve,
\[
 \widetilde H_\alpha^\lambda(B|R)_\rho
 =\log|B|-I_\alpha^\lambda(B:R)_{\rho;\pi_B},
 \qquad \frac12\le\alpha<1.
\]
Consequently, the right-hand side of~\eqref{eq:partial-min-entropy-exponent}
is
\[
 \max_{\alpha\in[\frac12,1]}\frac{1-\alpha}{\alpha}
 \bigl[h-\widetilde H_\alpha^\lambda(B|R)_\rho\bigr],
\]
with zero contribution at $\alpha=1$. This is precisely the expression
in~\cite[Theorem~A.1]{BCRT26}, with their $A$ and $q$ corresponding to
our $B$ and $h$. Their use of $1-\varepsilon^2$ in place of
$1-\varepsilon$ leaves the exponent unchanged
by~\eqref{eq:smoothing-error-comparison}.

\section{Conclusion and Discussion}\label{sec:discussion}
We have determined the exact strong converse exponents of quantum
convex splitting and entanglement-assisted quantum state splitting
in purified distance. For convex splitting, the results cover both
a fixed auxiliary state $\sigma_B^{\otimes n}$ and optimization over
arbitrary $\omega_{B^n}$. We have also obtained the corresponding
exponents for quantum state merging under a communication constraint,
catalytic quantum decoupling with the reference state fixed to $\rho_R$, and partially smoothed mutual
max-information for arbitrary finite-dimensional states.
These exponents admit single-letter characterizations in terms of the
club-sandwiched mutual information. The results provide operational
interpretations of this information quantity.

Several directions deserve further investigation. One is to determine
the exact reliability function under the purified distance. A complementary objective is to characterize the reliability
functions of the tasks considered here throughout their achievable
rate ranges. In particular, extending the rate ranges covered by
existing results for catalytic decoupling and communication-constrained
state merging~\cite{LYRel24} would provide a more complete description
of their asymptotic error behavior.

Resource constraints raise further questions. How do the strong
converse exponents change when communication and preshared entanglement
are constrained simultaneously? For catalytic decoupling, how much
auxiliary space is needed to attain the exponent obtained with
unrestricted ancillary systems, and what changes if the ancillary
system must be returned approximately unchanged? These questions would
clarify the resource requirements behind the optimal exponents and
their relation to existing communication--entanglement tradeoffs
and catalytic decoupling models~\cite{LWD16,Majenz17}.

\section*{Acknowledgment}
Generative AI, ChatGPT-6 Astra, assisted with developing the proof ideas, as well as preparing the manuscript. The authors thank Liyang Jing for helpful discussions about the quantum state splitting. The work of Shi-Bing Li and Ke Li was supported by NSFC under Grant 62571166.

\appendices
\renewcommand{\thetheorem}{\Alph{section}.\arabic{theorem}}

\section{Properties of the Club-Sandwiched Mutual Information}
\label{app:information}
\label{sec:information}
We establish the properties needed along the parameter curve
fixed in Section~\ref{sec:preliminaries}. For fixed $\sigma_B$,
additivity follows by tensorization of the optimizer characterization
in~\cite[Theorem~3.5]{RGT25}, following the method used for conditional
entropies in~\cite[Theorem~4.1]{RGT25}. The additional optimization
over $\sigma_B$ requires a saddle-point argument, which we give below.

\begin{proposition}[Additivity and continuity]
\label{prop:tensor}
Let $\rho_{RB}$ and $\rho'_{R'B'}$ be states. Along the parameter
curve $\lambda=(1-2\alpha)/(1-\alpha)$, for every
$\alpha\in[\frac12,1)$ we have
\begin{align}
	I_\alpha^{\lambda,\uparrow}(BB':RR')_{\rho\otimes\rho'}
	={}& I_\alpha^{\lambda,\uparrow}(B:R)_\rho
	+I_\alpha^{\lambda,\uparrow}(B':R')_{\rho'}.
	\label{eq:tensor}
\end{align}
If $\supp\rho_B\subseteq\supp\sigma_B$ and
$\supp\rho'_{B'}\subseteq\supp\sigma'_{B'}$, then also
\begin{align}
	I_\alpha^\lambda(BB':RR')_{\rho\otimes\rho';\sigma\otimes\sigma'}
	={}& I_\alpha^\lambda(B:R)_{\rho;\sigma}
	+I_\alpha^\lambda(B':R')_{\rho';\sigma'}.
	\label{eq:tensor-fixed}
\end{align}

The function $\alpha\mapsto I_\alpha^{\lambda,\uparrow}(B:R)_\rho$
is finite and continuous on $[\frac12,1)$. The same holds for
$\alpha\mapsto I_\alpha^\lambda(B:R)_{\rho;\sigma}$ whenever
$\supp\rho_B\subseteq\supp\sigma_B$. In each case, the value at
$\alpha=\frac12$ is given by the corresponding fidelity formula
in Section~\ref{sec:club-information}, and multiplication by
$(1-\alpha)/\alpha$ gives a continuous extension with value zero
at $\alpha=1$.
\end{proposition}

\subsection{A convex--concave representation}
We derive a variational representation of the club-sandwiched mutual information that is convex in the minimizing variables and concave in the auxiliary state $\sigma_B$.
This structure permits an interchange of the optimizations and provides the basis for the additivity and continuity arguments below.

In this section, we set
\begin{equation}\label{eq:Omega}
 \Omega=(\sqrt{\rho_R}\otimes I_B)\rho_{RB}(\sqrt{\rho_R}\otimes I_B).
\end{equation}
For any $\frac{1}{2}<\alpha<1$, we have
\begin{equation}\label{eq:polar}
 h_\alpha^\lambda(\rho;\eta_R,\sigma_B)
 =\|\sqrt\Omega(\eta_R^{\frac{1-2\alpha}{2\alpha}}\otimes\sigma_B^{\frac{1-\alpha}{2\alpha}})\|_{2\alpha}^2.
\end{equation}
\begin{lemma}
\label{lem:saddle}
For any $\frac{1}{2}<\alpha<1$, we have
\begin{align}
 2^{-\frac{1-\alpha}{\alpha} I_\alpha^\lambda(B:R)_{\rho;\sigma_B}}= &\inf_{\eta_R,Z_{RB}}g_\alpha(\eta_R,Z_{RB},\sigma_B),\label{eq:g-fixed}\\
 2^{-\frac{1-\alpha}{\alpha} I_\alpha^{\lambda,\uparrow}(B:R)_\rho}= &\sup_{\sigma_B}\inf_{\eta_R,Z_{RB}}g_\alpha(\eta_R,Z_{RB},\sigma_B)
 = \inf_{\eta_R,Z_{RB}}\sup_{\sigma_B} g_\alpha(\eta_R,Z_{RB},\sigma_B),\label{eq:saddle}
\end{align}
where $\eta_R\in\Sp(R)$, $Z_{RB}\in\Sp(RB)$, $\sigma_B\in\Sset(B)$, and
\begin{equation}\label{eq:g}
 g_\alpha(\eta_R,Z_{RB},\sigma_B)=
 \tr[(\eta_R^{\frac{1-2\alpha}{\alpha}}\otimes\sigma_B^{\frac{1-\alpha}{\alpha}})\sqrt\Omega Z_{RB}^{-\frac{1-\alpha}{\alpha}}\sqrt\Omega].
\end{equation}
For fixed $\sigma_B$, this function is jointly convex in $(\eta_R,Z_{RB})$.
For fixed $(\eta_R,Z_{RB})$, it is concave in $\sigma_B$. Consequently,
$\sigma_B\mapsto 2^{-\frac{1-\alpha}{\alpha} I_\alpha^\lambda(B:R)_{\rho;\sigma_B}}$ is concave.
\end{lemma}
\begin{proof}
From~\eqref{eq:polar}, we have
\begin{align*}
 2^{-\frac{1-\alpha}{\alpha}I_\alpha^\lambda(B:R)_{\rho;\sigma_B}}
=&\inf_{\eta_R\in\Sp(R)}
\left\|\sqrt\Omega
(\eta_R^{\frac{1-2\alpha}{2\alpha}}
  \otimes\sigma_B^{\frac{1-\alpha}{2\alpha}})\right\|_{2\alpha}^2\\
=&\inf_{\eta_R\in\Sp(R)}
\left\|\sqrt\Omega
(\eta_R^{\frac{1-2\alpha}{\alpha}}
  \otimes\sigma_B^{\frac{1-\alpha}{\alpha}})
\sqrt\Omega\right\|_\alpha\\
=&\inf_{\eta_R\in\Sp(R),\,Z_{RB}\in\Sp(RB)}
\tr\!\left[
(\eta_R^{\frac{1-2\alpha}{\alpha}}
  \otimes\sigma_B^{\frac{1-\alpha}{\alpha}})
\sqrt\Omega Z_{RB}^{-\frac{1-\alpha}{\alpha}}\sqrt\Omega
\right]\\
=&\inf_{\eta_R,Z_{RB}}g_\alpha(\eta_R,Z_{RB},\sigma_B),
\end{align*}
where the third equality is since the variational identity~\cite[Lemma~12]{MLDSFT13}
(see also~\cite[Lemma~3.4]{Tomamichel16})
\begin{equation}\label{eq:schatten-var}
	\|Y\|_\alpha
	=\inf_{Z_{RB}\in\Sp(RB)}\tr(YZ_{RB}^{-\frac{1-\alpha}{\alpha}})
\end{equation}
and cyclicity of
the trace. This proves~\eqref{eq:g-fixed}.

For fixed $\sigma_B$, set
$V=(I_R\otimes\sigma_B^{\frac{1-\alpha}{2\alpha}})\sqrt\Omega$.
Vectorization expresses
$g_\alpha(\eta_R,Z_{RB},\sigma_B)
=\tr[(\eta_R\otimes I_B)^{\frac{1-2\alpha}{\alpha}}
VZ_{RB}^{-\frac{1-\alpha}{\alpha}}V^*]$
as a quadratic form in the operator
\begin{equation}\label{eq:negative-powers}
 (\eta_R\otimes I_B)^{\frac{1-2\alpha}{\alpha}}
 \otimes(Z_{RB}^T)^{-\frac{1-\alpha}{\alpha}}.
\end{equation}
For positive definite operators $A,B$ on the same space and $t\in[0,1]$,
the weighted operator geometric mean is defined by~\cite{KA80}
\[
 A\mathbin{\#_t}B
 :=A^{1/2}\bigl(A^{-1/2}BA^{-1/2}\bigr)^tA^{1/2}.
\]
If $A$ and $B$ commute, then $A\mathbin{\#_t}B=A^{1-t}B^t$.
Thus the inverse of~\eqref{eq:negative-powers} can be written as
\begin{align*}
 &(\eta_R\otimes I_B)^{\frac{2\alpha-1}{\alpha}}
\otimes(Z_{RB}^T)^{\frac{1-\alpha}{\alpha}}
=\bigl[(\eta_R\otimes I_B)\otimes I_{RB}\bigr]
\mathbin{\#_{\frac{1-\alpha}{\alpha}}}
\bigl[I_{RB}\otimes Z_{RB}^T\bigr],
\end{align*}
Joint concavity of the weighted geometric
mean~\cite{KA80}, followed by order reversal and operator
convexity of inversion, makes~\eqref{eq:negative-powers}
jointly convex. Its quadratic form is therefore jointly
convex in $(\eta_R,Z_{RB})$. For fixed $(\eta_R,Z_{RB})$, operator concavity
of $\sigma_B\mapsto\sigma_B^{\frac{1-\alpha}{\alpha}}$ gives
concavity in $\sigma_B$.

The function $g_\alpha$ is continuous on
$\Sp(R)\times\Sp(RB)\times\Sset(B)$.
The minimizing domain $\Sp(R)\times\Sp(RB)$ is convex, and the maximizing domain
$\Sset(B)$ is compact and convex. Using Sion's minimax theorem~\cite{Sion58}, we have
\begin{align*}
 2^{-\frac{1-\alpha}{\alpha}I_\alpha^{\lambda,\uparrow}(B:R)_\rho}
=&\sup_{\sigma_B\in\Sset(B)}
2^{-\frac{1-\alpha}{\alpha}I_\alpha^\lambda(B:R)_{\rho;\sigma_B}}\\
=&\sup_{\sigma_B}\inf_{\eta_R,Z_{RB}}g_\alpha(\eta_R,Z_{RB},\sigma_B)\\
=&\inf_{\eta_R,Z_{RB}}\sup_{\sigma_B} g_\alpha(\eta_R,Z_{RB},\sigma_B).
\end{align*}
This finishes~\eqref{eq:saddle}. For $0\le s\le1$, concavity in $\sigma_B$ gives
\begin{align*}
 2^{-\frac{1-\alpha}{\alpha}
I_\alpha^\lambda(B:R)_{\rho;s\sigma_{B}+(1-s)\sigma_{B}'}}
=&\inf_{\eta_R,Z_{RB}}
g_\alpha(\eta_R,Z_{RB},s\sigma_{B}+(1-s)\sigma_{B}')\\
  \ge&\inf_{\eta_R,Z_{RB}}
\bigl[s g_\alpha(\eta_R,Z_{RB},\sigma_{B})
 +(1-s)g_\alpha(\eta_R,Z_{RB},\sigma_{B}')\bigr]\\
  \ge& s\inf_{\eta_R,Z_{RB}}g_\alpha(\eta_R,Z_{RB},\sigma_{B})
+(1-s)\inf_{\eta_R,Z_{RB}}g_\alpha(\eta_R,Z_{RB},\sigma_{B}')\\
=&s\,2^{-\frac{1-\alpha}{\alpha}I_\alpha^\lambda(B:R)_{\rho;\sigma_{B}}}
+(1-s)2^{-\frac{1-\alpha}{\alpha}I_\alpha^\lambda(B:R)_{\rho;\sigma_{B}'}}.
\end{align*}
This proves the last assertion.
\end{proof}

\subsection{Additivity of Proposition~\ref{prop:tensor}}
We prove additivity by showing that products of optimizers, or saddle points in the optimized case, remain optimal for tensor-product sources.
We first establish this property for positive definite source operators and then extend it to singular ones by regularization.

\begin{proof}[Proof of Proposition~\ref{prop:tensor}: additivity]
Fix $\frac12<\alpha<1$ and regard~\eqref{eq:polar}--\eqref{eq:g}
as expressions for an arbitrary nonzero positive operator
$\Omega$. We first assume $\Omega>0$; when $\sigma_B$ is fixed,
work on its support so that $\sigma_B>0$.
Since normalized full-rank states satisfy
$\eta_R^{\frac{1-2\alpha}{\alpha}}\ge I$ and
$Z_{RB}^{-\frac{1-\alpha}{\alpha}}\ge I$, we have
\begin{align}
 g_\alpha(\eta_R,Z_{RB},\sigma_B)
  \ge&\tr[(\eta_R^{\frac{1-2\alpha}{\alpha}}
  \otimes\sigma_B^{\frac{1-\alpha}{\alpha}})\Omega]
 \notag\\
  \ge&\lambda_{\min}(\Omega)
\tr(\eta_R^{\frac{1-2\alpha}{\alpha}})
\tr(\sigma_B^{\frac{1-\alpha}{\alpha}}),
 \label{eq:coercivity}\\
 g_\alpha(\eta_R,Z_{RB},\sigma_B)
  \ge&\lambda_{\min}(\sigma_B^{\frac{1-\alpha}{\alpha}})
\tr(\Omega Z_{RB}^{-\frac{1-\alpha}{\alpha}})
 \notag\\
  \ge&\lambda_{\min}(\sigma_B^{\frac{1-\alpha}{\alpha}})
\lambda_{\min}(\Omega)
\tr(Z_{RB}^{-\frac{1-\alpha}{\alpha}}).\notag
\end{align}
These bounds diverge when either minimizing state approaches
the boundary. Thus, for fixed $\sigma_B$, the infimum over
$(\eta_R,Z_{RB})$ is attained at a pair of full-rank states.
Evaluating the supremum over $\sigma_B$ at $\pi_B$ gives the same coercivity for
$\sup_{\sigma_B} g_\alpha(\eta_R,Z_{RB},\sigma_B)$. This supremum is
continuous on the domain of full-rank states $(\eta_R,Z_{RB})$,
so its infimum is also attained at a pair of full-rank states $(\eta_{R,*},Z_{RB,*})$.
The function $\sigma_B\mapsto\inf_{\eta_R,Z_{RB}}g_\alpha(\eta_R,Z_{RB},\sigma_B)$
is upper semicontinuous on the compact state space and attains
its supremum. Together with~\eqref{eq:saddle}, this gives
a state $\sigma_{B,*}$ satisfying
\begin{equation}\label{eq:rgt-g-saddle}
 g_\alpha(\eta_{R,*},Z_{RB,*},\sigma_B)
 \le g_\alpha(\eta_{R,*},Z_{RB,*},\sigma_{B,*})
 \le g_\alpha(\eta_R,Z_{RB},\sigma_{B,*})
\end{equation}
for all admissible states.
To see that $\sigma_{B,*}>0$, write
$g_\alpha(\eta_{R,*},Z_{RB,*},\sigma_B)
=\tr(\sigma_B^{\frac{1-\alpha}{\alpha}}Y_B)$, where
\[
 Y_B=\tr_R\!\left[
 (\eta_{R,*}^{\frac{1-2\alpha}{2\alpha}}\otimes I_B)
 \sqrt\Omega Z_{RB,*}^{-\frac{1-\alpha}{\alpha}}\sqrt\Omega
 (\eta_{R,*}^{\frac{1-2\alpha}{2\alpha}}\otimes I_B)
 \right]>0.
\]
The variational characterization in~\cite[Lemma~12]{MLDSFT13}
and~\cite[Lemma~3.4]{Tomamichel16} identifies its unique maximizer as
$\sigma_{B,*}=Y_B^{\frac{\alpha}{2\alpha-1}}/
\tr Y_B^{\frac{\alpha}{2\alpha-1}}>0$.

Define
\begin{equation}\label{eq:rgt-normalized-power}
 T_{\eta_R,\sigma_B}
 =\sqrt\Omega(\eta_R^{\frac{1-2\alpha}{2\alpha}}
  \otimes\sigma_B^{\frac{1-\alpha}{2\alpha}}),
 \qquad
 \Theta_{\eta_R,\sigma_B}
 =\frac{|T_{\eta_R,\sigma_B}|^{2\alpha}}
{\tr|T_{\eta_R,\sigma_B}|^{2\alpha}}.
\end{equation}
The norm $\|T_{\eta_R,\sigma_B}\|_{2\alpha}^2$ and the trace
$\tr|T_{\eta_R,\sigma_B}|^{2\alpha}$ have the same optimizers.
For fixed full-rank $\sigma_B$, apply~\cite[Theorem~3.5, arXiv version]{RGT25}
with $A=B=I$, fixed matrix
$K=\sqrt\Omega(I_R\otimes\sigma_B^{\frac{1-\alpha}{2\alpha}})$,
and optimized subsystem $R$.
Its negative-exponent conditions hold because
$(1-2\alpha)/\alpha\in(-1,0)$ and the trace exponent is
$\alpha>0$. Thus a full-rank $\eta_R$ is a global minimizer
if and only if
\begin{equation}\label{eq:stationary-R}
 \eta_R=\tr_B\Theta_{\eta_R,\sigma_B}.
\end{equation}
For fixed full-rank $\eta_R$, apply the same theorem with
$K=\sqrt\Omega(\eta_R^{\frac{1-2\alpha}{2\alpha}}\otimes I_B)$
and optimized subsystem $B$.
Here $(1-\alpha)/\alpha\in(0,1)$ and its product with the
trace exponent is $1-\alpha<1$, so a full-rank $\sigma_B$ is
a global maximizer if and only if
\begin{equation}\label{eq:stationary-B}
 \sigma_B=\tr_R\Theta_{\eta_R,\sigma_B}.
\end{equation}
All fixed matrices are invertible. Continuity in $\sigma_B$ ensures
that a maximizer over full-rank states is also a maximizer over all states.
The saddle triple above induces a saddle pair for the norm,
since~\eqref{eq:schatten-var} and~\eqref{eq:rgt-g-saddle} give
\begin{align*}
 \|T_{\eta_{R,*},\sigma_B}\|_{2\alpha}^2
=&\inf_{Z_{RB}} g_\alpha(\eta_{R,*},Z_{RB},\sigma_B)\\
 \le& g_\alpha(\eta_{R,*},Z_{RB,*},\sigma_B)\\
 \le& g_\alpha(\eta_{R,*},Z_{RB,*},\sigma_{B,*})\\
=&\|T_{\eta_{R,*},\sigma_{B,*}}\|_{2\alpha}^2\\
 \le&\inf_{Z_{RB}} g_\alpha(\eta_R,Z_{RB},\sigma_{B,*})\\
=&\|T_{\eta_R,\sigma_{B,*}}\|_{2\alpha}^2.
\end{align*}
In particular, $(\eta_{R,*},\sigma_{B,*})$ satisfies both optimality
conditions.

For source operators $\Omega_1$ and $\Omega_2$, the corresponding
operators satisfy, up to the canonical ordering of tensor factors,
$T_{\eta_{R_1}\otimes\eta_{R_2},\sigma_{B_1}\otimes\sigma_{B_2}}
=T_{\eta_{R_1},\sigma_{B_1}}\otimes T_{\eta_{R_2},\sigma_{B_2}}$ and
\begin{align*}
 \Theta_{\eta_{R_1}\otimes\eta_{R_2},\sigma_{B_1}\otimes\sigma_{B_2}}
=&\frac{|T_{\eta_{R_1},\sigma_{B_1}}\otimes T_{\eta_{R_2},\sigma_{B_2}}|^{2\alpha}}
 {\tr|T_{\eta_{R_1},\sigma_{B_1}}\otimes T_{\eta_{R_2},\sigma_{B_2}}|^{2\alpha}}
=\Theta_{\eta_{R_1},\sigma_{B_1}}\otimes\Theta_{\eta_{R_2},\sigma_{B_2}}.
\end{align*}
If $\eta_{R_1},\eta_{R_2}$ minimize the respective expressions
with $\sigma_{B_1},\sigma_{B_2}$ fixed,
partial tracing this identity gives
\begin{align*}
 \tr_{B_1B_2}
\Theta_{\eta_{R_1}\otimes\eta_{R_2},\sigma_{B_1}\otimes\sigma_{B_2}}
=&(\tr_{B_1}\Theta_{\eta_{R_1},\sigma_{B_1}})
\otimes(\tr_{B_2}\Theta_{\eta_{R_2},\sigma_{B_2}})
=\eta_{R_1}\otimes\eta_{R_2}.
\end{align*}
Thus~\eqref{eq:stationary-R} makes their product a global
minimizer on the joint system. Multiplicativity of Schatten
norms yields
\begin{align*}
 \inf_{\eta_{R_1R_2}}
\|T_{\eta_{R_1R_2},\sigma_{B_1}\otimes\sigma_{B_2}}\|_{2\alpha}^2
=&\|T_{\eta_{R_1}\otimes\eta_{R_2},\sigma_{B_1}\otimes\sigma_{B_2}}\|_{2\alpha}^2\\
=&\|T_{\eta_{R_1},\sigma_{B_1}}\|_{2\alpha}^2
\|T_{\eta_{R_2},\sigma_{B_2}}\|_{2\alpha}^2\\
=&\left(\inf_{\eta_{R_1}}\|T_{\eta_{R_1},\sigma_{B_1}}\|_{2\alpha}^2\right)
\left(\inf_{\eta_{R_2}}\|T_{\eta_{R_2},\sigma_{B_2}}\|_{2\alpha}^2\right).
\end{align*}
All infima over $\eta_R$ here are taken over full-rank states on
$\supp\rho_R$.
When $\sigma_B$ is also optimized, take saddle pairs for the two
tensor factors.
The same tensor-product identity also gives
$\tr_{R_1R_2}\Theta_{\eta_{R_1}\otimes\eta_{R_2},\sigma_{B_1}\otimes\sigma_{B_2}}
=\sigma_{B_1}\otimes\sigma_{B_2}$.
Both optimality conditions therefore hold on the joint system,
so the product pair is a saddle even when correlated auxiliary
states are allowed. The same norm factorization proves
multiplicativity of the optimized values.

We next allow singular $\Omega$.
For fixed auxiliary states, the identity
\begin{align*}
 &\left\|\sqrt\Omega
(\eta_R^{\frac{1-2\alpha}{2\alpha}}
  \otimes\sigma_B^{\frac{1-\alpha}{2\alpha}})\right\|_{2\alpha}^2
=\left\{\tr\left[
(\eta_R^{\frac{1-2\alpha}{2\alpha}}
  \otimes\sigma_B^{\frac{1-\alpha}{2\alpha}})
\Omega
(\eta_R^{\frac{1-2\alpha}{2\alpha}}
  \otimes\sigma_B^{\frac{1-\alpha}{2\alpha}})
\right]^\alpha\right\}^{1/\alpha}
\end{align*}
shows monotonicity in $\Omega$ by operator monotonicity of
the $\alpha$-power. Both optimizations preserve this order.
Given $\varepsilon>0$, choose a full-rank $\eta_{R,\varepsilon}$
within $\varepsilon$ of the infimum over $\eta_R$ at $\Omega$ for
the fixed state $\sigma_B$.
Then
\begin{align*}
 \inf_{\eta_R}\left\|\sqrt\Omega
(\eta_R^{\frac{1-2\alpha}{2\alpha}}
  \otimes\sigma_B^{\frac{1-\alpha}{2\alpha}})\right\|_{2\alpha}^2
 \le&\liminf_{\delta\downarrow0}\inf_{\eta_R}
\left\|\sqrt{\Omega+\delta I}
(\eta_R^{\frac{1-2\alpha}{2\alpha}}
  \otimes\sigma_B^{\frac{1-\alpha}{2\alpha}})\right\|_{2\alpha}^2\\
 \le&\limsup_{\delta\downarrow0}\inf_{\eta_R}
\left\|\sqrt{\Omega+\delta I}
(\eta_R^{\frac{1-2\alpha}{2\alpha}}
  \otimes\sigma_B^{\frac{1-\alpha}{2\alpha}})\right\|_{2\alpha}^2\\
 \le&\lim_{\delta\downarrow0}
\left\|\sqrt{\Omega+\delta I}
(\eta_{R,\varepsilon}^{\frac{1-2\alpha}{2\alpha}}
  \otimes\sigma_B^{\frac{1-\alpha}{2\alpha}})\right\|_{2\alpha}^2\\
=&\left\|\sqrt\Omega
(\eta_{R,\varepsilon}^{\frac{1-2\alpha}{2\alpha}}
  \otimes\sigma_B^{\frac{1-\alpha}{2\alpha}})\right\|_{2\alpha}^2\\
 \le&\inf_{\eta_R}\left\|\sqrt\Omega
(\eta_R^{\frac{1-2\alpha}{2\alpha}}
  \otimes\sigma_B^{\frac{1-\alpha}{2\alpha}})\right\|_{2\alpha}^2
+\varepsilon.
\end{align*}
Letting $\varepsilon\downarrow0$ proves convergence of the
values for fixed $\sigma_B$. When $\sigma_B$ is also optimized, use
$\inf_{\eta_R,Z_{RB}}\sup_{\sigma_B} g_\alpha$ in~\eqref{eq:saddle}
and choose an $\varepsilon$-optimal pair of full-rank states. At this
fixed pair, replacing $\Omega$ by $\Omega+\delta I$ changes
$g_\alpha$ uniformly over the compact set $\Sset(B)$.
The same comparison therefore proves convergence after
optimizing over $\sigma_B$.
These arguments apply to any positive perturbation converging
to $\Omega$ from above, in particular to
$(\Omega_1+\delta I)\otimes(\Omega_2+\delta I)$.
Passing to the limit in the identities for positive definite
source operators proves
multiplicativity for arbitrary nonzero positive source operators.
Finally,~\eqref{eq:Omega} respects tensor products, and applying
$-\frac{\alpha}{1-\alpha}\log$ gives~\eqref{eq:tensor-fixed}
and~\eqref{eq:tensor} for $\frac12<\alpha<1$.
\end{proof}

\subsection{Continuity and endpoints in Proposition~\ref{prop:tensor}}
We regularize the auxiliary states and derive approximation bounds that are uniform in the R\'enyi parameter, thereby establishing continuity of the weighted mutual informations.
We then evaluate the endpoint at $\alpha=\frac12$ in terms of fidelity and extend additivity to this endpoint.

\begin{proof}[Proof of Proposition~\ref{prop:tensor}: continuity and endpoints]
Let $\Omega$ be as in~\eqref{eq:Omega}. For the fixed-auxiliary statement, the assumption
$\supp\rho_B\subseteq\supp\sigma_B$ implies
$\supp\rho_{RB}\subseteq\supp\rho_R\otimes\supp\sigma_B$.
We may therefore restrict $B$ to $\supp\sigma_B$, on which
$\sigma_B$ is positive definite. For $0<\varepsilon<1$,
set
\[
 \eta_{R,\varepsilon}=(1-\varepsilon)\eta_R+\varepsilon\pi_R,
 \quad Z_{RB,\varepsilon}=(1-\varepsilon)Z_{RB}+\varepsilon\pi_{RB},
 \quad \sigma_{B,\varepsilon}=(1-\varepsilon)\sigma_B+\varepsilon\pi_B.
\]
For $\frac12<\alpha<1$, operator monotonicity of the positive powers and
antitonicity of the negative powers in~\eqref{eq:g} give
\begin{align*}
 g_\alpha(\eta_{R,\varepsilon},Z_{RB,\varepsilon},\sigma_B)
 \le&(1-\varepsilon)^{-1}g_\alpha(\eta_R,Z_{RB},\sigma_B),\\
 g_\alpha(\eta_R,Z_{RB},\sigma_{B,\varepsilon})
 \ge&(1-\varepsilon)^{\frac{1-\alpha}{\alpha}}
g_\alpha(\eta_R,Z_{RB},\sigma_B).
\end{align*}
Consequently, with all optimization variables normalized, we have
\begin{align*}
 \inf_{\eta_R,Z_{RB}}g_\alpha(\eta_R,Z_{RB},\sigma_B)
 \le&\inf_{\substack{\eta_R\ge\varepsilon\pi_R\\
  Z_{RB}\ge\varepsilon\pi_{RB}}}
g_\alpha(\eta_R,Z_{RB},\sigma_B) \\
 \le&(1-\varepsilon)^{-1}
\inf_{\eta_R,Z_{RB}}g_\alpha(\eta_R,Z_{RB},\sigma_B)
\end{align*}
and 
\begin{align*}
 (1-\varepsilon)^{\frac{1-\alpha}{\alpha}}
\inf_{\eta_R,Z_{RB}}\sup_{\sigma_B} g_\alpha(\eta_R,Z_{RB},\sigma_B)
 \le&\inf_{\substack{\eta_R\ge\varepsilon\pi_R\\
  Z_{RB}\ge\varepsilon\pi_{RB}}}
\sup_{\sigma_B\ge\varepsilon\pi_B}
g_\alpha(\eta_R,Z_{RB},\sigma_B)\\
 \le&(1-\varepsilon)^{-1}
\inf_{\eta_R,Z_{RB}}\sup_{\sigma_B} g_\alpha(\eta_R,Z_{RB},\sigma_B).
\end{align*}
The restricted optimization values are positive and continuous on
$[\frac12,1]$, since their domains are compact and all auxiliary
states are bounded away from zero. By these bounds, their logarithms
differ from the corresponding unrestricted logarithms by at most
$-\log(1-\varepsilon)$, uniformly for $\frac12<\alpha<1$.
The resulting pairwise bounds extend to the endpoints by continuity.
Hence the restricted logarithms form a uniformly Cauchy family on
$[\frac12,1]$ and converge to continuous extensions of the
unrestricted logarithms.

At $\alpha=\frac12$, the same regularization bounds apply, and
\eqref{eq:schatten-var} and~\eqref{eq:polar} give
\begin{align*}
 \inf_{Z_{RB}\in\Sp(RB)}
\tr[(I_R\otimes\sigma_B)\sqrt\Omega Z_{RB}^{-1}\sqrt\Omega]
 =&\|\sqrt\Omega(I_R\otimes\sqrt{\sigma_B})\|_1^2\\
 =&\|\sqrt\rho(\sqrt{\rho_R}\otimes\sqrt{\sigma_B})\|_1^2
  =F(\rho,\rho_R\otimes\sigma_B).
\end{align*}
The objective is convex in $Z_{RB}>0$ and linear in $\sigma_B$, with
$\Sset(B)$ compact. Sion's minimax theorem~\cite{Sion58} therefore yields
\begin{align*}
 \inf_{Z_{RB}\in\Sp(RB)}\sup_{\sigma_B\in\Sset(B)}
\tr[(I_R\otimes\sigma_B)\sqrt\Omega Z_{RB}^{-1}\sqrt\Omega]
 =&\sup_{\sigma_B\in\Sset(B)}\inf_{Z_{RB}\in\Sp(RB)}
\tr[(I_R\otimes\sigma_B)\sqrt\Omega Z_{RB}^{-1}\sqrt\Omega]\\
 =&\max_{\sigma_B\in\Sset(B)}F(\rho,\rho_R\otimes\sigma_B).
\end{align*}
Taking negative logarithms proves continuity of the weighted
mutual informations and identifies their values at $\alpha=\frac12$.
Dividing by $(1-\alpha)/\alpha$ gives continuity of the mutual
informations on $[\frac12,1)$, and taking
$\alpha\downarrow\frac12$ in~\eqref{eq:tensor-fixed}
and~\eqref{eq:tensor} proves additivity at that endpoint.
The zero limits of the weighted forms at $\alpha=1$ follow from
Proposition~\ref{prop:threshold}.
\end{proof}

\subsection{Limits case and positivity thresholds}
We establish the limits of the club-sandwiched mutual informations as $\alpha\uparrow1$ by comparing them with sandwiched R\'enyi divergences and Umegaki relative entropy.
These limits identify the first-order thresholds and determine precisely when the strong converse exponents are positive.
\begin{proposition}
\label{prop:threshold}
For a state $\sigma_B$ satisfying $\supp\rho_B\subseteq\supp\sigma_B$ and $\frac12\le\alpha<1$, we have
\begin{align}
 \Dtilde_\alpha(\rho\|\rho_R\otimes\sigma_B)
 \le & I_\alpha^\lambda(B:R)_{\rho;\sigma_B}
 \le D(\rho\|\rho_R\otimes\sigma_B),\label{eq:threshold-fixed}\\
 \inf_{\sigma_B}\Dtilde_\alpha(\rho\|\rho_R\otimes\sigma_B)
 \le & I_\alpha^{\lambda,\uparrow}(B:R)_\rho
 \le I(R:B)_\rho.\label{eq:threshold-opt}
\end{align}
As $\alpha\uparrow1$, the middle expressions converge to the
respective right-hand sides.
\end{proposition}

\begin{proof}
Fix $\frac12<\alpha<1$. Since $R$ is restricted to $\supp \rho_R$, $\rho_R$ has full rank. Then, we have
\begin{align*}
 I_\alpha^\lambda(B:R)_{\rho;\sigma_B}
=&-\frac{\alpha}{1-\alpha}\log
\inf_{\eta_R\in\Sp(R)}h_\alpha^\lambda(\rho;\eta_R,\sigma_B)\\
  \ge&-\frac{\alpha}{1-\alpha}\log
h_\alpha^\lambda(\rho;\rho_R,\sigma_B)\\
=&\Dtilde_\alpha(\rho\|\rho_R\otimes\sigma_B).
\end{align*}
For the upper bound, fix a state $\sigma_B$ satisfying
$\supp\rho_B\subseteq\supp\sigma_B$ and any $\eta_R\in\Sp(R)$, and set
$C_R=\rho_R^{1/2}\eta_R^{\frac{1-2\alpha}{\alpha}}\rho_R^{1/2}>0$.
The comparison between Belavkin--Staszewski and Umegaki
relative entropy~\cite{HP91}, applied to $\rho_R$ and
$\eta_R^{\frac{2\alpha-1}{\alpha}}$, gives
\begin{equation}\label{eq:BS}
 \tr\rho_R\log C_R
 \ge\tr\rho_R\log\rho_R
-\frac{2\alpha-1}{\alpha}\tr\rho_R\log\eta_R.
\end{equation}
Using this inequality and the monotonicity of R{\'e}nyi divergence in its order yields
\begin{align*}
 \log h_\alpha^\lambda(\rho;\eta_R,\sigma_B)
=&-\frac{1-\alpha}{\alpha}
\Dtilde_\alpha\!\left(
\rho\middle\|C_R^{\frac{\alpha}{1-\alpha}}\otimes\sigma_B
\right)\\
  \ge&-\frac{1-\alpha}{\alpha}
D\!\left(
\rho\middle\|C_R^{\frac{\alpha}{1-\alpha}}\otimes\sigma_B
\right)\\
=&-\frac{1-\alpha}{\alpha}\tr\rho\log\rho
+\tr\rho_R\log C_R
+\frac{1-\alpha}{\alpha}\tr\rho_B\log\sigma_B\\
  \ge&-\frac{1-\alpha}{\alpha}
D(\rho\|\rho_R\otimes\sigma_B)
+\frac{2\alpha-1}{\alpha}D(\rho_R\|\eta_R)\\
  \ge&-\frac{1-\alpha}{\alpha}
D(\rho\|\rho_R\otimes\sigma_B).
\end{align*}
Taking the infimum
over $\eta_R$ and multiplying by $-\frac{\alpha}{1-\alpha}$
proves the upper bound in~\eqref{eq:threshold-fixed}.
Optimizing the lower bound and choosing $\sigma_B=\rho_B$
for the upper bound now yield
\begin{align*}
 \inf_{\sigma_B}\Dtilde_\alpha(\rho\|\rho_R\otimes\sigma_B)
 \le&\inf_{\sigma_B} I_\alpha^\lambda(B:R)_{\rho;\sigma_B}\\
=&I_\alpha^{\lambda,\uparrow}(B:R)_\rho\\
 \le& I_\alpha^\lambda(B:R)_{\rho;\rho_B}\\
 \le& D(\rho\|\rho_R\otimes\rho_B)\\
=&I(R:B)_\rho.
\end{align*}
Continuity gives the inequalities for fixed $\sigma_B$
at $\alpha=\frac12$. For the optimized lower bound, the same
choice $\eta_R=\rho_R$ applies directly at that endpoint; the
optimized upper bound again follows by choosing $\rho_B$.

Since $D(\rho\|\rho_R\otimes\sigma_B)
=\lim\limits_{\alpha\uparrow1}
\Dtilde_\alpha(\rho\|\rho_R\otimes\sigma_B)$, \eqref{eq:threshold-fixed} directly implies $\lim\limits_{\alpha\uparrow 1} I_\alpha^{\lambda,\uparrow}(B:R)_{\rho,\sigma_B}= D(\rho\|\rho_R\otimes\sigma_B)$.

To justify the optimized limit, fix $0<\varepsilon<1$.
On the compact set of states $\sigma_B\ge\varepsilon\pi_B$,
the sandwiched divergences are continuous in $\sigma_B$,
increase with $\alpha$, and converge to the continuous
function $D(\rho\|\rho_R\otimes\sigma_B)$~\cite{MLDSFT13}.
Dini's theorem gives uniform convergence, by applying it to
an increasing sequence of orders and using monotonicity
between consecutive orders. For any state $\sigma_B$, let
$\sigma_{B,\varepsilon}=(1-\varepsilon)\sigma_B+\varepsilon\pi_B$.
We have
\begin{align*}
 \Dtilde_\alpha(\rho\|\rho_R\otimes\sigma_{B,\varepsilon})
 \le&\Dtilde_\alpha\bigl(
\rho\big\|\rho_R\otimes(1-\varepsilon)\sigma_B\bigr)
=\Dtilde_\alpha(\rho\|\rho_R\otimes\sigma_B)
-\log(1-\varepsilon).
\end{align*}
Hence, we have
\begin{equation}\label{eq:2}
\inf_{\sigma_B\ge\varepsilon\pi_B}
\Dtilde_\alpha(\rho\|\rho_R\otimes\sigma_B)
+\log(1-\varepsilon) \leq \inf_{\sigma_B} \Dtilde_\alpha(\rho\|\rho_R\otimes\sigma_{B,\varepsilon}) +\log(1-\varepsilon) \leq \inf_{\sigma_B}\Dtilde_\alpha(\rho\|\rho_R\otimes\sigma_B).
\end{equation}
Since
$D(\rho\|\rho_R\otimes\sigma_B)
=I(R:B)_\rho+D(\rho_B\|\sigma_B)$, we obtain
\begin{align*}
 I(R:B)_\rho+\log(1-\varepsilon)
 \le&\inf_{\sigma_B\ge\varepsilon\pi_B}
D(\rho\|\rho_R\otimes\sigma_B)+\log(1-\varepsilon)\\
=&\lim_{\alpha\uparrow1}
\inf_{\sigma_B\ge\varepsilon\pi_B}
\Dtilde_\alpha(\rho\|\rho_R\otimes\sigma_B)
+\log(1-\varepsilon)\\
 \le&\liminf_{\alpha\uparrow1}\inf_{\sigma_B}
\Dtilde_\alpha(\rho\|\rho_R\otimes\sigma_B)\\
 \le&\liminf_{\alpha\uparrow1}
I_\alpha^{\lambda,\uparrow}(B:R)_\rho\\
 \le& I(R:B)_\rho.
\end{align*}
The equality uses uniform convergence on the restricted
state space, and the next inequality follows from \eqref{eq:2}. Letting
$\varepsilon\downarrow0$ proves the optimized limit.
\end{proof}



\begin{thebibliography}{10}
\providecommand{\url}[1]{#1}
\csname url@samestyle\endcsname
\providecommand{\newblock}{\relax}
\providecommand{\bibinfo}[2]{#2}
\providecommand{\BIBentrySTDinterwordspacing}{\spaceskip=0pt\relax}
\providecommand{\BIBentryALTinterwordstretchfactor}{4}
\providecommand{\BIBentryALTinterwordspacing}{\spaceskip=\fontdimen2\font plus
\BIBentryALTinterwordstretchfactor\fontdimen3\font minus
  \fontdimen4\font\relax}
\providecommand{\BIBforeignlanguage}[2]{{%
\expandafter\ifx\csname l@#1\endcsname\relax
\typeout{** WARNING: IEEEtran.bst: No hyphenation pattern has been}%
\typeout{** loaded for the language `#1'. Using the pattern for}%
\typeout{** the default language instead.}%
\else
\language=\csname l@#1\endcsname
\fi
#2}}
\providecommand{\BIBdecl}{\relax}
\BIBdecl

\bibitem{ADJ17}
A.~Anshu, V.~K. Devabathini, and R.~Jain, ``Quantum communication using
  coherent rejection sampling,'' \emph{Physical Review Letters}, vol. 119,
  no.~12, p. 120506, 2017.

\bibitem{AJW18Redistribution}
A.~Anshu, R.~Jain, and N.~A.~Warsi,
``A one-shot achievability result for quantum state redistribution,''
\emph{IEEE Transactions on Information Theory},
vol.~64, no.~3, pp.~1425--1435, 2018.

\bibitem{AJW18SlepianWolf}
A.~Anshu, R.~Jain, and N.~A.~Warsi,
``A generalized quantum Slepian--Wolf,''
\emph{IEEE Transactions on Information Theory},
vol.~64, no.~3, pp.~1436--1453, 2018.

\bibitem{AJW19Networks}
A.~Anshu, R.~Jain, and N.~A.~Warsi,
``Building blocks for communication over noisy quantum networks,''
\emph{IEEE Transactions on Information Theory},
vol.~65, no.~2, pp.~1287--1306, 2019.

\bibitem{AJW19Measurement}
A.~Anshu, R.~Jain, and N.~A.~Warsi,
``Convex-split and hypothesis testing approach to one-shot quantum
measurement compression and randomness extraction,''
\emph{IEEE Transactions on Information Theory},
vol.~65, no.~9, pp.~5905--5924, 2019.

\bibitem{Majenz17}
\BIBentryALTinterwordspacing
C.~Majenz, M.~Berta, F.~Dupuis, R.~Renner, and M.~Christandl, ``Catalytic
  decoupling of quantum information,'' \emph{Physical Review Letters}, vol.
  118, p. 080503, 2017.

\bibitem{AHJ18}
A.~Anshu, M.-H.~Hsieh, and R.~Jain,
``Quantifying resources in general resource theory with catalysts,''
\emph{Physical Review Letters},
vol.~121, no.~19, Art.~no.~190504, 2018.

\bibitem{BCG25}
M.~Berta, H.-C.~Cheng, and L.~Gao, ``Quantum broadcast channel simulation
via multipartite convex splitting,'' \emph{Communications in
Mathematical Physics}, vol.~406, no.~2, Art.~no. 36, 2025.

\bibitem{ABJT20}
A.~Anshu, M.~Berta, R.~Jain, and M.~Tomamichel, ``Partially smoothed
  information measures,'' \emph{IEEE Transactions on Information Theory},
  vol.~66, no.~8, pp. 5022--5036, 2020.

\bibitem{RMT23}
N.~Ramakrishnan, M.~Tomamichel, and M.~Berta, ``Moderate deviation expansion
  for fully quantum tasks,'' \emph{IEEE Transactions on Information Theory},
  vol.~69, no.~8, pp. 5041--5059, 2023.

\bibitem{LYRel24}
\BIBentryALTinterwordspacing
K.~Li and Y.~Yao, ``Reliability function of quantum information decoupling via
  the sandwiched {R\'enyi} divergence,'' \emph{Communications in Mathematical
  Physics}, vol. 405, p. 160, 2024.

\bibitem{CG23}
H.-C.~Cheng and L.~Gao,
``Tight one-shot analysis for convex splitting with applications
in quantum information theory,''
\emph{IEEE Transactions on Information Theory},
vol.~71, no.~11, pp.~8573--8594, 2025.

\bibitem{cheng2026exponential}
H.-C.~Cheng, L.~Gao, S.-B.~Li, and H.~Qiu,
``Exponential analysis for trace-distance errors in quantum information theory,''
arXiv:2611.34468, 2026. [Online]. Available:
\url{https://arxiv.org/abs/2611.34468}

\bibitem{ADHW09}
A.~Abeyesinghe, I.~Devetak, P.~Hayden, and A.~Winter,
``The mother of all protocols: Restructuring quantum information's
family tree,'' \emph{Proceedings of the Royal Society A:
Mathematical, Physical and Engineering Sciences}, vol.~465,
no.~2108, pp.~2537--2563, 2009.

\bibitem{BCR11}
M.~Berta, M.~Christandl, and R.~Renner, ``The quantum reverse {Shannon} theorem
  based on one-shot information theory,'' \emph{Communications in Mathematical
  Physics}, vol. 306, no.~3, pp. 579--615, 2011.

\bibitem{Devetak06}
I.~Devetak, ``Triangle of dualities between quantum communication
protocols,'' \emph{Physical Review Letters}, vol.~97, no.~14,
Art.~no.~140503, 2006.

\bibitem{LWD16}
F.~Leditzky, M.~M. Wilde, and N.~Datta, ``Strong converse theorems using
  {R\'enyi} entropies,'' \emph{Journal of Mathematical Physics}, vol.~57,
  no.~8, p. 082202, 2016.

\bibitem{LY24}
\BIBentryALTinterwordspacing
K.~Li and Y.~Yao, ``Operational interpretation of the sandwiched {R\'enyi}
  divergence of order $\frac{1}{2}$ to $1$ as strong converse exponents,''
  \emph{Communications in Mathematical Physics}, vol. 405, no.~2, p.~22, 2024.

\bibitem{BY25}
\BIBentryALTinterwordspacing
M. Berta and Y. Yao, ``Strong converse exponents of partially smoothed information measures,'' in \emph{2026 IEEE International Symposium on Information Theory (ISIT)}, pp. 1--6, 2026.
\BIBentrySTDinterwordspacing

\bibitem{BCRT26}
\BIBentryALTinterwordspacing
M.~Berta, H.-C. Cheng, R.~Rubboli, and M.~Tomamichel, ``Strong converse
  exponent of quantum state merging,'' 2026, arXiv:2608.27202, version 1.
  [Online]. Available: \url{https://arxiv.org/abs/2608.27202}
\BIBentrySTDinterwordspacing

\bibitem{SinghWilde2026}
V. Singh and M. M. Wilde,
``The strong converse exponent of quantum state redistribution,''
Hexagon preprint, arXiv-style identifier: 2612.04963v1, 2026.
Available at: \url{https://hexagonmath.org/2612.04963v1}.

\bibitem{GeorgeBertaTomamichel2026}
I. George, M. Berta, and M. Tomamichel,
``Rényi quantum conditional mutual information,''
arXiv:2612.34883, 2026.

\bibitem{MLDSFT13}
M.~M{\"u}ller-Lennert, F.~Dupuis, O.~Szehr, S.~Fehr, and M.~Tomamichel, ``On
  quantum {R\'enyi} entropies: A new generalization and some properties,''
  \emph{Journal of Mathematical Physics}, vol.~54, no.~12, p. 122203, 2013.

\bibitem{WWY14}
M.~M.~Wilde, A.~Winter, and D.~Yang, ``Strong converse for the
classical capacity of entanglement-breaking and {Hadamard}
channels via a sandwiched {R\'enyi} relative entropy,''
\emph{Communications in Mathematical Physics},
vol.~331, no.~2, pp.~593--622, 2014.

\bibitem{LQZ}
\BIBentryALTinterwordspacing
S.-B. Li, H.~Qiu, and X.~Zhang, ``Strong converse exponents of quantum soft
  covering and privacy amplification,'' 2026, arXiv:2608.16452, version 2.
  [Online]. Available: \url{https://arxiv.org/abs/2608.16452}
\BIBentrySTDinterwordspacing

\bibitem{MO17}
\BIBentryALTinterwordspacing
M.~Mosonyi and T.~Ogawa, ``Strong converse exponent for classical-quantum
  channel coding,'' \emph{Communications in Mathematical Physics}, vol. 355,
  no.~1, pp. 373--426, 2017.

\bibitem{LYEA24}
K.~Li and Y.~Yao, ``Strong converse exponent for
entanglement-assisted communication,''
\emph{IEEE Transactions on Information Theory},
vol.~70, no.~7, pp.~5017--5029, 2024.

\bibitem{BYD26}
M.~Berta and Y.~Yao, ``Strong converse exponent of quantum
dichotomies,'' \emph{IEEE Transactions on Information Theory},
vol.~72, no.~2, pp.~1212--1219, 2026.

\bibitem{LLY26}
S.-B.~Li, K.~Li, and L.~Yu, ``Two-parameter {R\'enyi}
information quantities with applications to privacy amplification
and soft covering,'' \emph{IEEE Transactions on Information Theory},
vol.~72, no.~8, pp.~5370--5391, 2026.

\bibitem{RT26}
R.~Rubboli and M.~Tomamichel, ``The strong converse exponent
of composable randomness extraction against quantum side
information,'' \emph{IEEE Transactions on Information Theory},
early access, 2026, doi: 10.1109/TIT.2026.3738454.

\bibitem{Sion58}
M.~Sion, ``On general minimax theorems,'' \emph{Pacific Journal of
  Mathematics}, vol.~8, no.~1, pp. 171--176, 1958.

\bibitem{HT16}
M.~Hayashi and M.~Tomamichel, ``Correlation detection and an operational
interpretation of the R\'enyi mutual information,'' \emph{Journal of
Mathematical Physics}, vol. 57, no.~10, Art.~no. 102201, 2016.

\bibitem{Uhlmann76}
A.~Uhlmann, ``The ``transition probability'' in the state space of a
  $*$-algebra,'' \emph{Reports on Mathematical Physics}, vol.~9, no.~2, pp.
  273--279, 1976.

\bibitem{Araki90}
H.~Araki, ``On an inequality of {Lieb} and {Thirring},'' \emph{Letters in
  Mathematical Physics}, vol.~19, no.~2, pp. 167--170, 1990.

\bibitem{HOW05}
M.~Horodecki, J.~Oppenheim, and A.~Winter, ``Partial quantum information,''
  \emph{Nature}, vol.~436, pp.~673--676, 2005.

\bibitem{GPW05}
B.~Groisman, S.~Popescu, and A.~Winter,
``Quantum, classical, and total amount of correlations
in a quantum state,'' \emph{Physical Review A},
vol.~72, no.~3, Art.~no.~032317, 2005.

\bibitem{HOW07}
M.~Horodecki, J.~Oppenheim, and A.~Winter, ``Quantum state merging and
  negative information,'' \emph{Communications in Mathematical Physics},
  vol.~269, no.~1, pp.~107--136, 2007.

\bibitem{OYB26}
A.~Oufkir, Y.~Yao, and M.~Berta, ``Exponents for classical--quantum
channel simulation in purified distance,'' \emph{IEEE Transactions on
Information Theory}, vol.~72, no.~7, pp. 4537--4554, 2026.

\bibitem{RGT25}
\BIBentryALTinterwordspacing
R.~Rubboli, M.~M.~Goodarzi, and M.~Tomamichel,
``Quantum conditional entropies from convex trace functionals,''
\emph{Communications in Mathematical Physics}, vol.~407,
Art.~no.~180, 2026. 

\bibitem{Tomamichel16}
M.~Tomamichel, \emph{Quantum Information Processing with Finite Resources:
Mathematical Foundations}, ser.~SpringerBriefs in Mathematical Physics,
vol.~5. Cham, Switzerland: Springer, 2016.

\bibitem{KA80}
F.~Kubo and T.~Ando, ``Means of positive linear operators,''
  \emph{Mathematische Annalen}, vol. 246, no.~3, pp. 205--224, 1980.

\bibitem{HP91}
F.~Hiai and D.~Petz, ``The proper formula for relative entropy and its
  asymptotics in quantum probability,'' \emph{Communications in Mathematical
  Physics}, vol. 143, no.~1, pp. 99--114, 1991.
\end{thebibliography}
\end{document}